%% file: main.tex
\documentclass[%
reprint,
amsmath,
 amssymb,
 aps,
pra,
]{revtex4-2}

\usepackage{graphicx}
\usepackage{dcolumn}
\usepackage{bm}
\usepackage[export]{adjustbox} 
\usepackage{subcaption} 
\usepackage{siunitx} 
\usepackage{float} 
\usepackage{braket} 
\usepackage{tensor} 
\usepackage{bm} 
\usepackage{scalerel,stackengine} 
\usepackage{outlines}
\usepackage[]{pdfcomment}
\usepackage{mathtools} 
\usepackage[boxed]{algorithm}
\usepackage[noend]{algpseudocode}
\usepackage{xcolor}
\usepackage[normalem]{ulem} 
\usepackage{dsfont} 
\usepackage[inline]{enumitem}
\usepackage[T1]{fontenc}

\newcommand{\mbeq}{\overset{!}{=}}
\renewcommand{\eqref}[1]{Eq.~(\ref{#1})}
\newcommand*\Laplace{\mathop{}\!\mathbin\bigtriangleup}

\renewcommand{\phi}{\varphi}
\newcommand{\xbf}{\bm{x}}
\newcommand{\zetabf}{\bm{\zeta}}

\newcommand{\appropto}{\mathrel{\vcenter{
  \offinterlineskip\halign{\hfil$##$\cr
    \propto\cr\noalign{\kern2pt}\sim\cr\noalign{\kern-2pt}}}}}

\begin{document}


\title{Diffraction effects and aberrations in matter-wave lensing of BECs}

\author{Nico Schwersenz}
\author{Nadja Augst}%
\author{Albert Roura}
\affiliation{German Aerospace Center (DLR),~Institute of Quantum Technologies,
Wilhelm-Runge-Straße 10, 89081 Ulm, Germany}



\begin{abstract}

The sensitivity of many high-precision measurements based on atom interferometry is greatly enhanced by long interferometer times. Long-baseline facilities involving 100-m atomic fountains as well as the microgravity conditions of experiments in space enable times of several seconds or even tens of seconds.
Keeping a small size of the freely expanding atom cloud for such long evolution times requires very low expansion velocities, which can be achieved by using ultracold atoms combined with matter-wave lensing techniques. This work deals with a detailed modeling, through semi-analytical methods and numerical simulations, of the matter-wave lensing of Bose-Einstein condensates (BECs).
Previous studies have typically focused on regimes where the expansion dynamics can be understood in terms of a superfluid dominated by the mean-field interaction and the time evolution can be reduced to a simple scaling law. In contrast, we provide here a detailed investigation of effects that arise due to the wave nature of the BEC.
These include diffraction effects connected to the finite size of the condensate, which become important for well-collimated BECs that result from applying a suitable lensing potential when the atom cloud is already rather dilute.
In addition, our analysis of the aberrations caused by anharmonicities of the lensing potential reveals the appearance of fringes in the density profile of the BEC as a result of self-interference.
Such an effect is absent in simulations based on ensembles of classical particles, which correspond to the geometric optics approximation of the matter-wave dynamics.
The results are well approximated by analytical treatments that provide valuable insight and an intuitive understanding.
All our findings are supported by detailed, full 3D numerical simulations of the Gross-Pitaevskii equation. Furthermore, for isotropic and axially symmetric configurations, we introduce dimensional reduction approaches that lead to a substantial speed-up and reduction of the required computational resources. Notably, for the axially symmetric case, we have developed an efficient method based on Hankel transforms, which is, to the best of our knowledge, the first application of such methods to this kind of problem.
\end{abstract}

\maketitle

\section{Introduction}
\input{1introduction}

\section{Physical description}
\label{sec:physical}
\input{2physical_description}

\section{BEC with spherical symmetry}
\label{sec:isotropic_bec}
\input{3isotropic_bec}

\section{BEC with axial symmetry}
\label{sec:axial_bec}
\input{4axially_symmetric_bec}

\section{Axially symmetric configuration as an approximation}
\label{sec:approximation}
\input{5approximation}

\section{Anharmonic lensing potentials}
\label{sec:anharmonic}
\input{6anharmonic}

\section{Conclusion}
\label{sec:conclusion}
\input{7conclusion}

\appendix
\input{8appendix}

\bibliography{references}
\end{document}

%% file: 1introduction.tex
Long interferometer times play an essential role in many high-precision measurements based on atom interferometry, where they lead to greatly enhanced sensitivity \cite{Bongs_2019,Asenbaum_2020,Overstreet_2022}. Times of several seconds, or even tens of seconds, can be reached with long-baseline facilities involving 10-m atomic fountains \cite{Dickerson_2013,Zhou_2011,Schilling_2020,Badurina_2020} and even 100-m ones \cite{Abe_2021,Aice_2026,tvlbai_workshop_2,Zhan_2019}, as well as with experiments in space \cite{Frye_2021,Aguilera_2014,Struckmann_2024,Leveque_2023,Woerner_2023} thanks to the microgravity conditions that they afford. 
Keeping a small size of the freely expanding atom cloud for such long evolution times requires very low expansion velocities, which can be achieved by using ultracold atoms combined with matter-wave lensing techniques \cite{Muentinga_2013,Kovachy_2015b,Kovachy_2015a,Deppner_2021,Xiong_2026}. A comprehensive characterization and optimization of the latter is therefore of central importance.

This work deals with a detailed modeling, through semi-analytical methods and numerical simulations, of the matter-wave lensing of BECs.
Previous studies \cite{Corgier_2018,Meister_2023,Pichery_2023} have typically focused on regimes where the expansion dynamics can be understood in terms of a superfluid dominated by the mean-field interaction and the time evolution can be reduced to a simple scaling law~\cite{Castin_1996,Kagan_1996}. In contrast, we provide here a detailed investigation of effects that arise due to the wave nature of the BEC.
These include diffraction effects connected to the finite size of the condensate, which become important for well-collimated BECs that result from applying a suitable lensing potential when the atom cloud is already rather dilute.
In addition, our analysis of the aberrations caused by anharmonicities of the lensing potential reveals the appearance of fringes in the density profile of the BEC as a result of self-interference.

The paper is organized as follows. In Sec.~\ref{sec:physical} the three-dimensional equations of motion in physical coordinates are rewritten in a convenient form for the numerical implementation that involves comoving coordinates and dimensionless variables.
Secs.~\ref{sec:isotropic_bec} and \ref{sec:axial_bec} deal with the time evolution of spherically and axially symmetric BECs, respectively.
Particular attention is paid to diffraction effects, the conditions under which they arise, and differences between the isotropic and anisotropic cases.
The use-case of the axially symmetric BEC is extended in Sec.~\ref{sec:approximation} by showing that with a specific choice of the external potential, its time evolution approximates the evolution of a general anisotropic BEC in one given direction.
This fact can be exploited, for example, to study the effects of anharmonicities of the lensing potential when they are mainly in a single direction, as shown in Sec.~\ref{sec:anharmonic}. The resulting aberrations, investigated in that section, exhibit a fringe pattern in the density profile that can be understood as a consequence of self-interference. These features can be described by analytical and semi-analytical treatments, which are compared with the numerical simulations and found to agree well.
Finally, the conclusions and outlook are provided in Sec.~\ref{sec:conclusion}.
A number of technical details are left for the appendices.

%% file: 2physical_description.tex
As a first step towards describing the dynamics of a cloud of cold atoms, only the condensate fraction (BEC) is considered here and higher-excited states are neglected. The main focus of this paper is on matter-wave lensing of BECs, and so the equation governing its dynamics is brought into a shape, that separates the mean expansion from the diffraction effects. This method is well adapted to the physical setup and allows for an efficient computation of the wave function of the BEC. 
\subsection{The underlying equation}
\label{subsec:gpe}
All atoms are in the ground state and cooled down to the point where their wave functions overlap. They form a pure state, that can be described by a single wave function $\psi$. In this mean-field approximation, atom-atom collisions are accounted for by adding a repulsive pseudopotential proportional to the atom density $\rho(\mathbf{x})=N|\psi(\mathbf{x},t)|^2$ to the Hamiltonian. We choose to separate the total atom number of the BEC, $N$, from the wave function, which is now normalized: $\langle \psi | \psi \rangle = 1$. Named after its developers, the equation describing the dynamics of a BEC is called the Gross-Pitaevskii equation: 
\begin{equation}
    i \hbar \partial_t \psi(\xbf, t) = \left\{ 
    - \frac{\hbar^2}{2m} \Laplace +
    V(\xbf, t) +
    g N |\psi(\xbf, t)|^2
    \right\}
    \psi(\xbf, t).
    \label{eq:gpe}
\end{equation}
The symbol $\Laplace=\nabla^2$ is commonly used for the Laplace operator and $m$ is the mass of the atoms. The effective interaction strength of the atoms, $g=4\pi\hbar^2 a_\mathrm{s}/m$, is based on the s-wave scattering length $a_\mathrm{s}$, which is around 100 Bohr radii in $^{87}\mathrm{Rb}$. 

In this work we mainly discuss a harmonic potential for the trap and lens, 
\begin{equation}
    V_2(\xbf, t) = \frac{m}{2} \xbf^T \Omega^2(t) \xbf,
\end{equation}
which is a first approximation to any potential of experimental interest in the context of atom interferometry, and already offers a rich phenomenology, in particular \textit{diffraction effects}. 
In the last Sec.~\ref{sec:anharmonic} we add a cubic anharmonicity to the lens,
\begin{equation}
    V_3(\xbf, t) = \frac{m}{2} \omega^2(t) z^3 / \sigma
    \label{eq:anharmonic_potential}
\end{equation}
and describe the \textit{aberrations} of the wave function.

\subsection{Matter-wave lensing}
Ref.~\cite{Ammann_1997} (see also refs.~\cite{Chu_1986,Morinaga_1999}) introduced a technique to cool atoms below the photon recoil temperature. An atom cloud is initially held in a (ideally) harmonic trap. At $t=0$, the trap is released and the cloud expands freely. Because of the dilution, atom-atom interactions quickly become negligible, and the energy of the system is purely kinetic. For a very short time, the trapping potential is turned on, which reduces the width of the wave function in momentum space. In fact, the pulse duration is so short that initially it was described by a delta function, hence the name delta-kick collimation (DKC). Analogous to a ray of light collimated by a thin lens, but with the roles of light and matter reversed, the process is also called matter-wave lensing. The BEC after the lens is often one order of magnitude or more larger than in the initial trap and its expansion rate is close to zero. With the limited space of the experimental setup in mind, that is the ideal condition for cold atom experiments based on atom interferometry, with applications such as gradiometry and fundamental-physics research.

In practice, the method has led to very low temperatures--often in the $\si{\pico\kelvin}$ range or below--of the resulting BEC (\cite{Kovachy_2015b,Luan_2018,Li_2019,Deppner_2021,Xiong_2026}). Since the mean-field energy first has to be converted into kinetic energy before a lens can remove it, it is clear that an extended free expansion time leads to lower temperatures. However, a practical limit is the size of the waist of the Gaussian beam sourcing the lensing potential (or the harmonic region of a magnetic trap), which restricts the BEC size, the free expansion time and consequently the achievable effective temperature.

\subsection{Scaling Approach}
\label{subsec:scaling}
During times where the external potential is turned off, the BEC is freely expanding and growing in size rapidly. One step to prepare \eqref{eq:gpe} for a numerical implementation is to capture most of this expansion by a co-moving coordinate frame (or grid) following \cite{Kagan_1996,Castin_1996}. We transform into the co-expanding grid, $\zetabf$, with a scaling matrix $\Lambda$ via $\zetabf = \Lambda^{-1}(t) \xbf$.
By inserting the ansatz 
\begin{equation}
    \psi(\xbf, t) = \{\text{det}[\Lambda(t)]\}^{-\frac{1}{2}} 
    e^{i\beta(t)} e^{i\Phi(\zetabf, t)} \psi_\Lambda(\zetabf, t)
    \label{eq:psi_rescaled}
\end{equation}
for the wave function into \eqref{eq:gpe}, we can separate the mean expansion of the BEC governed by  $\Lambda$ from diffraction effects due to the finite size of the BEC, which are described by a modified version of the GPE. The factor $\text{det}[\Lambda(t)]^{-\frac{1}{2}}$ guarantees the normalization stays constant over time, $\beta(t)$ is a global phase factor dependent on the energy of the ground state, $\mu$, and $\Phi(\zetabf, t)$ absorbs highly-oscillating features due to the expansion. Those terms read
\begin{align}
    \beta(t) &= - \frac{\mu}{\hbar} \int_{t_0}^t dt' \{\text{det}[\Lambda(t')]\}^{-1}, \\
    \Phi(\zetabf, t) &= \frac{m}{2\hbar} \zetabf^T A(t) \zetabf,\\ 
    A(t) &= \Lambda^T \frac{d\Lambda}{dt},
 \end{align}
and are obtained by performing the change of coordinates $(\xbf, t)\xrightarrow[]{}(\zetabf, t')$. 
Inserting the ansatz \eqref{eq:psi_rescaled} into \eqref{eq:gpe} and replacing the operators with \eqref{eq:operators_scaling1} and \eqref{eq:operators_scaling2}, we arrive at an equation of the form $i\partial_t \psi_\Lambda = (\hat{H} + f(\zeta^2)) \psi_\Lambda$. The scalar function $f(\zeta^2)$ collects all the terms quadratic in $\zeta$. Making the choice $f(\zeta^2)=0$ results in an ordinary differential equation (ODE) for the scaling matrix:
\begin{equation}
    \Lambda^T(t) \left( \frac{d^2\Lambda}{dt^2} 
    + \Omega^2(t) \Lambda(t)
        \right)
    = \frac{\Omega^2(t_0)}{\text{det}\Lambda(t)}.
    \label{eq:ode}
\end{equation}
This is a reasonbable choice, since the remaining equation now structurally resembles \eqref{eq:gpe}, 
\begin{eqnarray}
    i \partial_{\bar{t}} \psi_\Lambda
    =&& \left\{ - \frac{1}{2} \nabla^T \zetabf 
    (\Lambda^T \Lambda)^{-1} \nabla_{\zetabf}\right.
    + \frac{1}{\text{det}\Lambda} \cdot 
    \nonumber\\&&
    \left. \left[
    \frac{1}{2} \zetabf^T \Omega^2(t_0) \zetabf 
    + gN|\psi_\Lambda|^2 - \mu
    \right] \right\}
    \psi_{\Lambda}.
    \label{eq:gpe_scaling}
\end{eqnarray}

By extracting the mean expansion, which takes the shape of a simple ODE (\eqref{eq:ode}) out of the GPE the time evolution of the wave function becomes considerably easier to solve: In the limit of high atom numbers the kinetic part (first term inside the curly bracket) can be neglected and there is an analytical solution to the wave function, the time-dependent Thomas-Fermi (TDTF) state
\begin{equation}
    \psi^2_{\Lambda,\mathrm{TF}}(\zetabf,t) = \max\left( 0, \frac{1}{gN} \left(\mu - \frac{m}{2} \zetabf^T \Omega^2_0 \zetabf \right) \right).
    \label{eq:time-dependent_thomas-fermi}
\end{equation}
It is an extension to the stationary Thomas-Fermi state in that it does not only hold inside a trap, where $\Omega(t)=\Omega(0)$, $\Lambda(t)=id$ and $\zeta(t)=x$, but for arbitrary lensing schemes $\Omega(t)$. The time evolution in that case is entirely contained in the scaling matrix $\Lambda(t)$ given by the solution to \eqref{eq:ode}.

\subsection{Dimensionless Variables}
\label{subsec:dimless}
To fully utilize the dynamic range of floating-point numbers, the remaining Hamiltonian (\eqref{eq:gpe_scaling}, curly brackets) is brought into a dimensionless form by dividing time and space by characteristic scales,
\begin{equation}
    \zeta \, \xrightarrow[]{} \Bar{\zeta} = \frac{\zeta}{a}, \quad
    t \, \xrightarrow{} \Bar{t} = \omega_\mathrm{m} t, \quad \text{with} \quad
    a = \left( \frac{\hbar}{m\omega_\mathrm{m}} \right)^\frac{1}{2}.
    \label{eq:dimensionless_variables}
\end{equation}
$\omega_m$ is the geometric mean of the angular frequencies of the external potential and $a$ is the harmonic oscillator length. It is then natural to define the following dimensionless quantities:
\begin{equation}
    \bar{\Omega} = \frac{\Omega}{\omega_\mathrm{m}}, \quad \bar{g} = \frac{4\pi a_s}{a}, \quad \bar{\mu} = \frac{\mu}{\hbar \omega_\mathrm{m}}.
\end{equation}

We arrive at an equation that describes the diffraction effects of the BEC beyond the pure expansion of a Thomas-Fermi profile
\begin{eqnarray}
    i \partial_{\bar{t}} \psi_\Lambda
    =&& \left\{ - \frac{1}{2} \nabla^T_{\bar{\zetabf}} 
    (\Lambda^T \Lambda)^{-1} \nabla_{\bar{\zetabf}}\right.
    + \frac{1}{\text{det}\Lambda} \cdot 
    \nonumber\\&&
    \left. \left[
    \frac{1}{2} \bar{\zetabf}^T \bar{\Omega}^2(t_0) \bar{\zetabf} 
    + \bar{g} N |\psi_\Lambda|^2 - \bar{\mu}
    \right] \right\}
    \psi_{\Lambda}.
    \label{eq:gpe_rescaled}
\end{eqnarray}
To improve the readability we drop all the bars in the following.

%% file: 3isotropic_bec.tex
From a symmetry standpoint, the easiest case to treat is an isotropic BEC.  In spherical coordinates, the Hamiltonian can be split into terms dependent on the radial coordinate plus terms dependent on the angles. Isotropic wave functions are independent of the angular coordinates, namely $\psi(\mathbf{r})=\psi(r)$.
Thus, we are left with an effectively one-dimensional GPE for the radial coordinate. Additionally, the scaling approach becomes particularly simple, as detailed below. Although cross-optical dipole traps are generally anisotropic, a small asphericity is achievable by carefully adjusting the laser intensities \cite{Li_2019}. Magnetic traps can also be used \cite{Hodby_2000}, but they often suffer from anharmonicities. Those are treated in Sec.~\ref{sec:anharmonic}.

One can always find an orthogonal frame where $\Omega$ and $\Lambda$ are diagonal. Moreover, in the isotropic case they are proportional to the identity matrix and involve only one degree of freedom: $\Lambda(t) = \lambda(t) \, \mathrm{diag}(1,1,1)$ and $\Omega(t) = \omega(t) \, \mathrm{diag}(1,1,1)$. Then \eqref{eq:ode} reduces to 
\begin{equation}
    \lambda(t) \left( \frac{d^2\lambda}{dt^2} 
    + \omega^2(t) \lambda(t)
        \right)
    = \frac{\omega^2(t_0)}{\lambda(t)^3},
    \label{eq:scaling_isotropic}
\end{equation}
and the GPE for the radially symmetric wave function $\psi_\Lambda(\zeta_r)$ reads
\begin{align}
    i\partial_t \psi_\Lambda &= \left\{  -\frac{1}{2} \left[ \frac{\partial^2_{\zeta_r}}{\lambda^2} \right] \right. \nonumber \\
    &\left. + \frac{1}{2\lambda^3} \left[ \zeta_r^2 + gN\left|\psi_\Lambda\right|^2 - \mu \right]\right\} \psi_\Lambda.
    \label{eq:gpe_isotropic1}
\end{align}
How we solve \eqref{eq:scaling_isotropic} is outlined in App.~\ref{sec:lambda_ode}, tools for solving \eqref{eq:gpe_isotropic1} are explained in App.~\ref{sec:numerical_tools} and details on the dimensional reduction to 1D can be found in App.~\ref{sec:dimensional_reduction_1d}.

\subsection{Mean expansion}
In the limit of high atom numbers, the density of a BEC exhibits the shape of an inverted parabola given by the Thomas-Fermi approximation (\eqref{eq:time-dependent_thomas-fermi}) and the time evolution boils down to solving the $\Lambda$-ODE (\eqref{eq:scaling_isotropic}), which tells us how much the Thomas-Fermi radius is expanding, $R_{\text{TF}}(t)=\lambda(t)\,R_{\text{TF}}(0)$. Corrections to that coming from a finite atom number are discussed in Sec.~\ref{subsec:diffraction_isotropic}. 

\begin{figure}
  \includegraphics[width=1\linewidth, left]{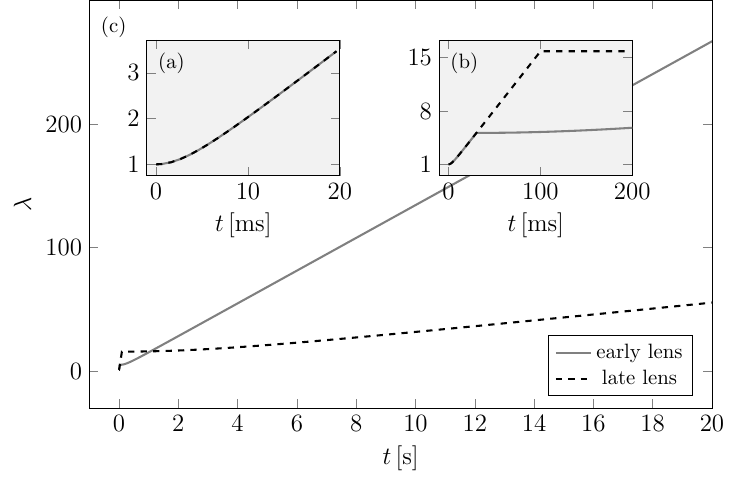}
\caption{Mean expansion of an isotropic BEC including a matter-wave lens at $t_\mathrm{L}=\SI{30}{\milli\second}$  (grey) or $t_\mathrm{L}=\SI{100}{\milli\second}$ (black); (a) initial expansion phase; (b) lensing pulse; (c) long-time evolution}
\label{fig:scaling_isotropic} 
\end{figure}

Fig.~\ref{fig:scaling_isotropic} shows two solutions to the ODE--both with the same trap potential, $\omega=2\pi\cdot\SI{30}{\hertz}$, therefore the initial expansion phase is identical (a). The lensing potential has the same strength as the initial trapping potential, and is applied at $t_\mathrm{L}=\SI{30}{\milli\second}$ for $\Delta t_\mathrm{L}\approx\SI{0.9}{\milli\second}$ (grey) and $t_\mathrm{L}=\SI{100}{\milli\second}$ for $\Delta t_\mathrm{L}\approx\SI{0.3}{\milli\second}$ (black), respectively (b).

Although the duration of both lensing pulses was set to stop the expansion, the remaining mean-field energy as a driving force will cause a reacceleration. A longer expansion phase before the lens reduces the mean-field energy and the asymptotic expansion rate is smaller, meaning that the size of the BEC is better contained at late times ($t>\SI{1}{\second}$, see (c)). 

\subsection{Diffraction effects}
\label{subsec:diffraction_isotropic}
With the finite number of atoms constituting the BEC, finite-size effects coming from the kinetic part of the Hamiltonian cause deviations from the Thomas-Fermi profile (\eqref{eq:time-dependent_thomas-fermi}). 
Based on the different decay rates of the kinetic term $\propto 1/\lambda^2$ and the potential term $\propto 1/\lambda^3$ in \eqref{eq:gpe_isotropic1}, we divide the dynamics of a BEC into three regimes:
\begin{itemize}
    \item \textit{Mean-field regime}: The time dependent Thomas-Fermi approximation holds, meaning that the entire time evolution of the wave function is given by the scaling function $\lambda$ (while $\partial_t \psi_\Lambda=0$).
    \item \textit{Diffraction regime}: As the BEC dilutes, the mean-field energy is suppressed and finite-size effects from the kinetic part of the Hamiltonian become relevant. This entails deviations of the wave function from the time dependent TF state ($\partial_t \psi_\Lambda\neq 0$).
    \item \textit{Far-field regime}: At late times, the BEC is so dilute that neither the mean-field nor finite-size effects play a role. The time evolution of the wave function is again given by the scaling function $\lambda$ ($\partial_t \psi_\Lambda=0$). However, the shape of the BEC (specifically $\psi_\Lambda$) can be very different from Thomas-Fermi.
\end{itemize}

\begin{figure}
  \includegraphics[width=1\linewidth, left]{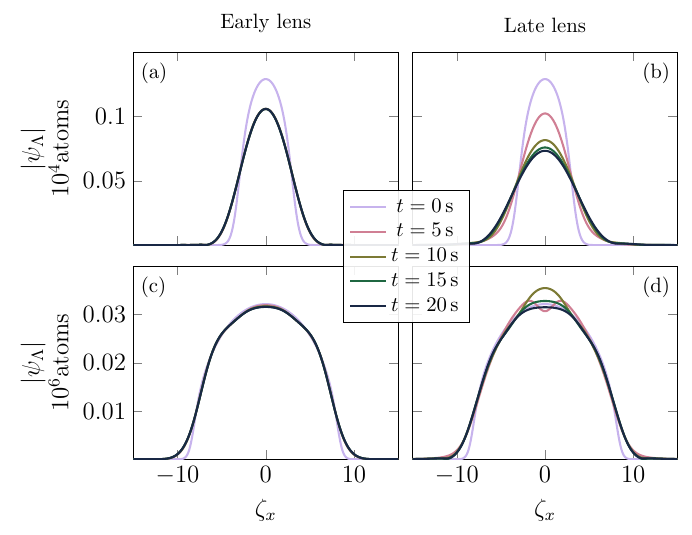}
\caption{Time evolution of a spherically symmetric BEC without the mean expansion (Fig.~\ref{fig:scaling_isotropic}). Two atom numbers for each of the two lensing pulses are considered. (a): The finite size of the small BEC causes diffraction effects early on, which are quickly subdued as the re-expansion phase sets in. (b and d): A late matter-wave lens restricts the expansion of the BEC and sustains diffraction effects over a long time period. (c): The mean field dominates for most of the time and the BEC enters the far-field regime without much distortions.} 
\label{fig:diffraction_isotropic} 
\end{figure}

How much time is spent in these regimes depends on the lensing scheme (Fig.~\ref{fig:scaling_isotropic}) and the number of atoms consituting the BEC. We examine four cases in Fig.~\ref{fig:diffraction_isotropic} --the two lensing schemes from before and two atom numbers ($N \in (10^4, 10^6)$)--and continue by going through them one by one starting with the simplest case. 

(c): High atom number, early lens: We observe that the scaling approach works very well and $\psi_\Lambda$ shows almost no time evolution from $0-20\,\si{\second}$ ($5,10,15,20\,\si{\second}$ overlap); With the high atom number, the Thomas-Fermi approximation is very good for the ground state. Since the lens is applied relatively early at $\SI{30}{\milli\second}$, the mean-field energy still dominates over finite-size effects after the lens. The BEC enters the far-field regime with minimal deviations from TF. 

(a): Low atom number, early lens: Diffraction effects are significant and happen before $\SI{5}{\second}$; Due to the low atom number, the Thomas-Fermi approximation is not very good for the ground state. The mean-field energy is low, finite-size effects are relevant right after release from the trap and $\psi_\Lambda$ evolves away from TF. The relatively fast expansion after the lens (compare Fig.~\ref{fig:scaling_isotropic}, grey) supresses all terms of the Hamiltonian quickly such that the BEC only spends a short time in the diffraction regime before entering the far-field regime.

(b): Low atom number, late lens: The BEC exhibits diffraction effects for about $\SI{20}{\second}$; As in (a), the Thomas-Fermi approximation is not very good and finite-size effects appear early on. The difference to (a), however, is that the late lens at $\SI{100}{\milli\second}$ collimates the BEC for a long period ($\lambda\approx \mathrm{const.}$). Finite-size effects ($\propto 1/\lambda^2$) therefore persist for around $\SI{20}{\second}$ before the BEC enters the far-field regime.

(d): High atom number, late lens: Diffraction effects are more intricate around the center of the BEC and develop over $\mathcal{O}(\SI{20}{\second})$; Although the Thomas-Fermi approximation holds for the ground state, it does not apply at late times. The application of the late lens rebalances kinetic and mean-field parts of the Hamiltonian: The mean-field energy is reduced by a factor $1/\lambda^3$, whereas the kinetic part is reduced by $1/\lambda^2$. Both terms are small, but not negligible and as in (b) stay that way for about $\SI{20}{\second}$. Diffraction effects set in, persist for a long time, but are smaller and more localized due to the higher atom number.

%% file: 4axially_symmetric_bec.tex
Describing the system in cylindrical coordinates $(r,z)$ while neglecting the angular dependence allows us to make the following simplifications:
\begin{align}
    \psi_\Lambda(\bm{\zeta},t) &= \psi_\Lambda(\zeta_r,\zeta_z,t)\\
    \Lambda(t) &= \mathrm{diag}(\lambda_r,\lambda_r,\lambda_z)(t)\\
    \Omega(t) &= \mathrm{diag}(\omega_r,\omega_r,\omega_z)(t).
\end{align}

The axially symmetric case is simpler than the full 3D case, but more intricate than an isotropic model discussed in the previous section. Although the axes are assumed to be orthogonal, the BEC dynamics along those directions is coupled through the nonlinear nature of the GPE, as will be discussed in Sec.~\ref{sec:diffraction_axi-symm}. The two components of the ODE are
\begin{align}
    \left( \frac{d^2 \lambda_r}{dt^2} + \omega_r^2(t) \lambda_r(t) \right)
    &= \frac{\omega_r^2(t_0)}{\lambda_r^3(t)  \lambda_z(t)}, 
    \label{eq:scaling_axi-symmetric_r}\\
    \left( \frac{d^2 \lambda_z}{dt^2} + \omega_z^2(t) \lambda_z(t) \right)
    &= \frac{\omega_z^2(t_0)}{\lambda_r^2(t)  \lambda_z^2(t)}.
    \label{eq:scaling_axi-symmetric_z}
\end{align}

In analogy to the treatment of the isotropic BEC, we reduce the dimensionality to effectively 2D by factorizing the wave function into $r-$ and $z-$dependent parts, while omitting the angular dependence, $\psi(\theta)=\mathrm{const.}$ (this time there is only one angle to be discarded). For details on the implementation, in particular Hankel transforms, we refer to App.~\ref{sec:dimensional_reduction_a} and \ref{sec:dimensional_reduction_b}. The GPE for the axially symmetric wave function $\psi_\Lambda(\zeta_r, \zeta_z)$ then reads
\begin{eqnarray}
    i \partial_t \psi_\Lambda =&& \left\{
    -\frac{1}{2} \left[ \frac{\partial_{\zeta_r}^2}{\lambda_r^2} + \frac{\partial_{\zeta_z}^2}{\lambda_z^2} \right]
    \right.
    \nonumber \\ &&
    \left. + \frac{1}{\lambda_r^2 \lambda_z} \left[ \frac{1}{2 \omega_m^2} 
    \left( \omega_r^2(t_0) \zeta_r^2 + \omega_z^2(t_0) \zeta_z^2 \right) 
    \right. \right.
    \nonumber \\ &&
    \left. \left.+ gN\left|\psi_\Lambda\right|^2 - \mu \right]
    \right\} \psi_\Lambda.
    \label{eq:gpe_axial1}
\end{eqnarray}

\subsection{Mean expansion}
\begin{figure}
    \includegraphics[width=1\linewidth, left]{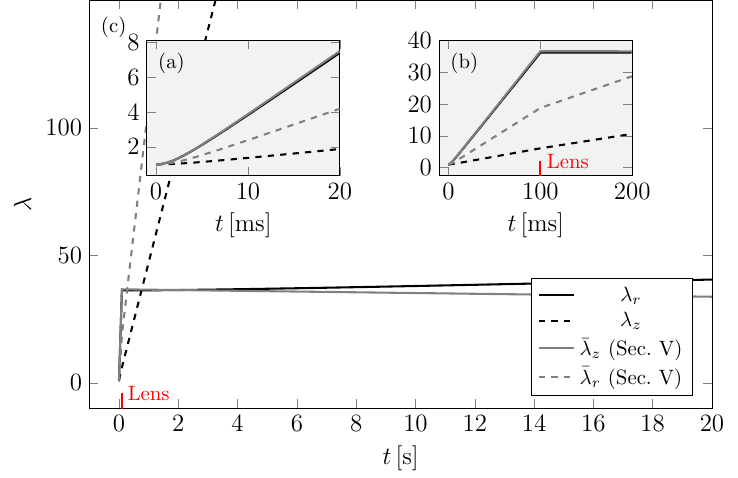}
    \caption{Scaling of the prolate BEC (black) vs. the oblate BEC (grey) in the radial- and z-direction with the late lens. (a) initial expansion phase; (b) lensing pulse; (c) long-time evolution; By adjusting the trap frequencies we can align $\bar{\lambda}_r \approx \lambda_z$ (solid lines) reasonably well.}
    \label{fig:expansion_toy_phys}
\end{figure}

An axially symmetric BEC is prepared in a trap with frequencies $f_r = \SI{60}{\hertz} \neq f_z = \SI{20}{\hertz}$ (prolate trap, cigar-shaped trap). After release, the r-direction expands faster due to the broader momentum width; see the black lines in Fig.~\ref{fig:expansion_toy_phys}(a), which fits the observed inversion of the aspect ratio \cite{Roy_2007}, \cite{Henn_2009}. (The grey lines will be used for a comparison in Sec.~\ref{sec:mean_expansion_prolate_oblate}.) An (astigmatic) lens with the same frequencies is applied at $t_\mathrm{L}=\SI{100}{\milli\second}$ for $\Delta t_\mathrm{L} = \SI{70}{\micro\second}$, which collimates $\lambda_r$, while $\lambda_z$ continues to expand, although at a slower rate than before (\ref{fig:expansion_toy_phys}b). Over $\SI{20}{\second}$, the radial direction grows about $12\%$ (\ref{fig:expansion_toy_phys}c), while the z-direction expands $\sim 150$-fold.

In comparison to the isotropic BEC, the axially symmetric BEC can be collimated better in one direction. The reexpansion in that direction is supressed by the dilution of the BEC in the orthogonal direction. The associated diffraction effects are sustained even longer than in the isotropic BEC.

\subsection{Diffraction effects}
\label{sec:diffraction_axi-symm}
The time-evolution of the $10^4$-atom BEC and $10^6$-atom BEC (Fig.~\ref{fig:diffraction_axi-symm}) differs, since the two BECs pass the mean-field, diffraction and far-field regime outlined in the previous Sec.~\ref{subsec:diffraction_isotropic} at a different pace. 
Additionally, there are two terms sourcing finite-size effects in \eqref{eq:gpe_axial1}, and the major contribution comes from the collimated direction. 
The regimes can be inferred from Fig.~\ref{fig:expansion_toy_phys} (black lines; the grey lines will become relevant in the next section):

\begin{figure}
\includegraphics[width=1\linewidth, left]{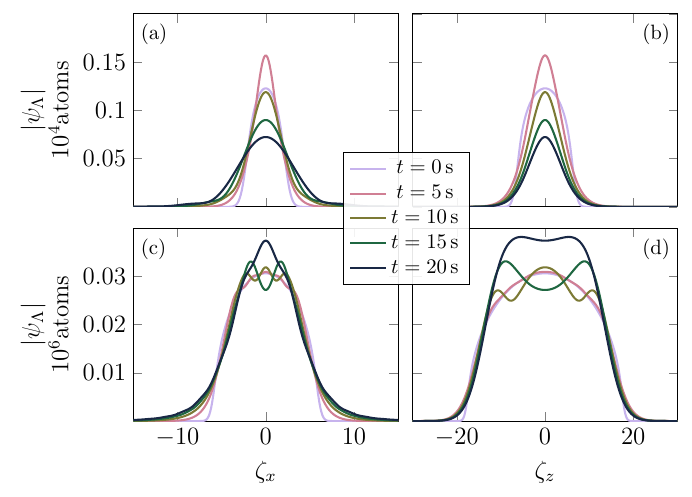}
\caption{Time evolution of two axially symmetric BEC following the same lensing scheme. Plotted are sections through the origin. Diffraction effects start immediately after the trap release in the $10^4$-atom BEC and around $\SI{5}{\second}$ in the $10^6$-atom BEC and continue past $\SI{20}{\second}$.}
\label{fig:diffraction_axi-symm}
\end{figure}

The $10^4$-atom BEC starts in the diffraction regime right away, as the atom number and therefore the mean-field energy is low. Diffraction effects start immediately and persist for a long time. Since the mean field is so weak, the kinetic terms in both directions source the time evolution: Before the lens and to a lesser degree beyond that, the term $H_k(z)\propto 1/\lambda_z^2$ contributes to the diffraction. Later on, it is mostly the term $H_k(r)\propto 1/\lambda_z^2$ from the well-collimated direction driving the time evolution (see also App.~\ref{sec:finite_size_effects}). The far-field regime is not reached by $\SI{20}{\second}$ and the wave function evolves further past that time. 

The $10^6$-atom BEC starts in the mean-field regime, with a strong mean-field energy due to the high atom number. Until $\mathcal{O}(\SI{5}{\second})$ there is almost no time evolution and the time-dependent Thomas-Fermi approximation holds nicely. The dilution of the BEC takes so long, since there is only one expanding direction, the $z$-direction. 
Then, analogous to the $10^4$-atom BEC, the finite-size effects from the well-collimated radial direction set in as the BEC enters the diffraction regime: Wave-like patterns emerge close to the center of the BEC, and $\psi_\Lambda$ develops long tails in the well-collimated radial direction through $H_K(r)$. Each radial section $\psi_\Lambda(r, z_i)$ experiences a different time evolution, and so the axial sections $\psi_\Lambda(r_i, z)$ also evolve in time, but show different features. In particular, the wave function does not develop long tails in the $z$-direction. The time-evolution continues past $\SI{20}{\second}$ and $\psi_\Lambda$ does not enter the far-field regime, yet.

%% file: 5approximation.tex
In some cases, where a fully three-dimensional treatment is needed for an exact solution to the GPE, the axially symmetric model outlined in the previous section can still serve as an approximate solution. The goal is to reduce the computational demand, and create headroom that allows for the inclusion of anharmonicities (see the next Sec.~\ref{sec:anharmonic}).\\

\subsection{Trap layout}
One might be interested in the time evolution of a BEC along one direction and the other directions are less relevant. This is the case, for example, when the trap and lens contain anharmonicities predominantly in one direction. The trap layout might be fully anisotropic without an exact symmetry. We can approximate this BEC with an axially symmetric one by keeping the lensing potential (including the anharmonicity) in the one direction of interest, while the others are treated jointly with a harmonic lens. 
A special, but common case to the general three dimensional and fully anisotropic BEC is described in the following. 

Imagine the $x$- and $y$-direction having the same trapping frequency, so that they would naturally constitute the radial coordinate, but there might be an additional anharmonicity in one of the two directions, say in $x$ (Magnetic traps in atom chips often exhibit this property, see ref.~\cite{Corgier_2018}, which comes from the layout of the chip wire.). The common treatment of $x$ and $y$ via a radial coordinate fails, and an exact solution requires a three-dimensional model, which is computationally costly. Furthermore, anharmonicities cause aberration effects, which add to the computational demand, and the memory of a single GPU can easily become a bottleneck in a 3D simulation (more on that in Appendix~\ref{sec:benchmark}).

To reduce the computational demand, we approximate the wave function $\psi(x,y,z,t)$ of the BEC by an axially symmetric one, $\bar{\psi}(r,z,t)$. The time evolution in the direction containing the anharmonicity should be similar, i.e. $\bar{\psi}(0,z,t) \approx \psi(x,0,0,t)$, which is achieved by making specific choices for the trap and lens frequencies. 
Since the majority of the time evolution is contained in the scaling approach, ideally the two relevant scaling functions agree, $\bar{\lambda}_z(t) = \lambda_r(t)$. However, that is only possible within certain approximations explained below.

\subsection{Remapping of trap frequencies}
During the \textit{free-expansion phase} the external potential is turned off, $\Omega(t)=0$, and our premise of matching the two relevant scaling functions $\bar{\lambda}_z \approx \lambda_r$ translates \eqref{eq:scaling_axi-symmetric_r} and \eqref{eq:scaling_axi-symmetric_z} into 
\begin{equation}
    \lambda_r \partial_t^2 \lambda_r = \frac{\omega^2_r}{\lambda_r^2 \lambda_z} \mbeq \frac{\bar{\omega}^2_z}{\bar{\lambda}_r^2 \bar{\lambda}_z} = \bar{\lambda}_z \partial_t^2 \bar{\lambda}_z
    \label{eq:match_ode_1}
\end{equation}
The task boils down to finding new trap frequencies $\bar{\Omega}$, which are the only parameters we have control over. 

If we consider a time right after the release of the external trap, $t=0$ and $\Lambda=\bar{\Lambda}=\mathds{1}$, we obtain the first constraint $\bar{\omega}_z = \omega_r$ from \eqref{eq:match_ode_1}. Beyond that, the coupled nature of the ODE prevents us from finding an analytic solution, and we resort to semianalytical tools using the Thomas-Fermi approximation.

As the BEC dilutes, the mean-field energy is converted to kinetic energy according to
\begin{align}
    gN \left\langle |\psi(\hat{\xbf}, 0)|^2 \right\rangle &= N\lim_{t\xrightarrow[]{}\infty} \left\langle \frac{\hat{\bm{p}}^2}{2m} \right\rangle \nonumber \\
    &\approx \frac{mN}{2} \frac{1}{7} (a \bar{\zeta}'_{r,\mathrm{TF}})^2 \sum_i \left[ \dot{\lambda}_i \frac{\omega_\mathrm{m}}{\omega_i} \right]^2,
    \label{eq:asymptotic_energy}
\end{align}
where the second line can be understood intuitively as the sum of the expansion energies. The prefactors characterize the Thomas-Fermi state in ellipsoidal coordinates, $\zeta'_i = w_i/w_\mathrm{m} \zeta_i$ (where the BEC has a spherical symmetry; for hints on the calculation see App.~\ref{sec:asymptotic_energies}).

\begin{figure}
    \includegraphics[width=1\linewidth, left]{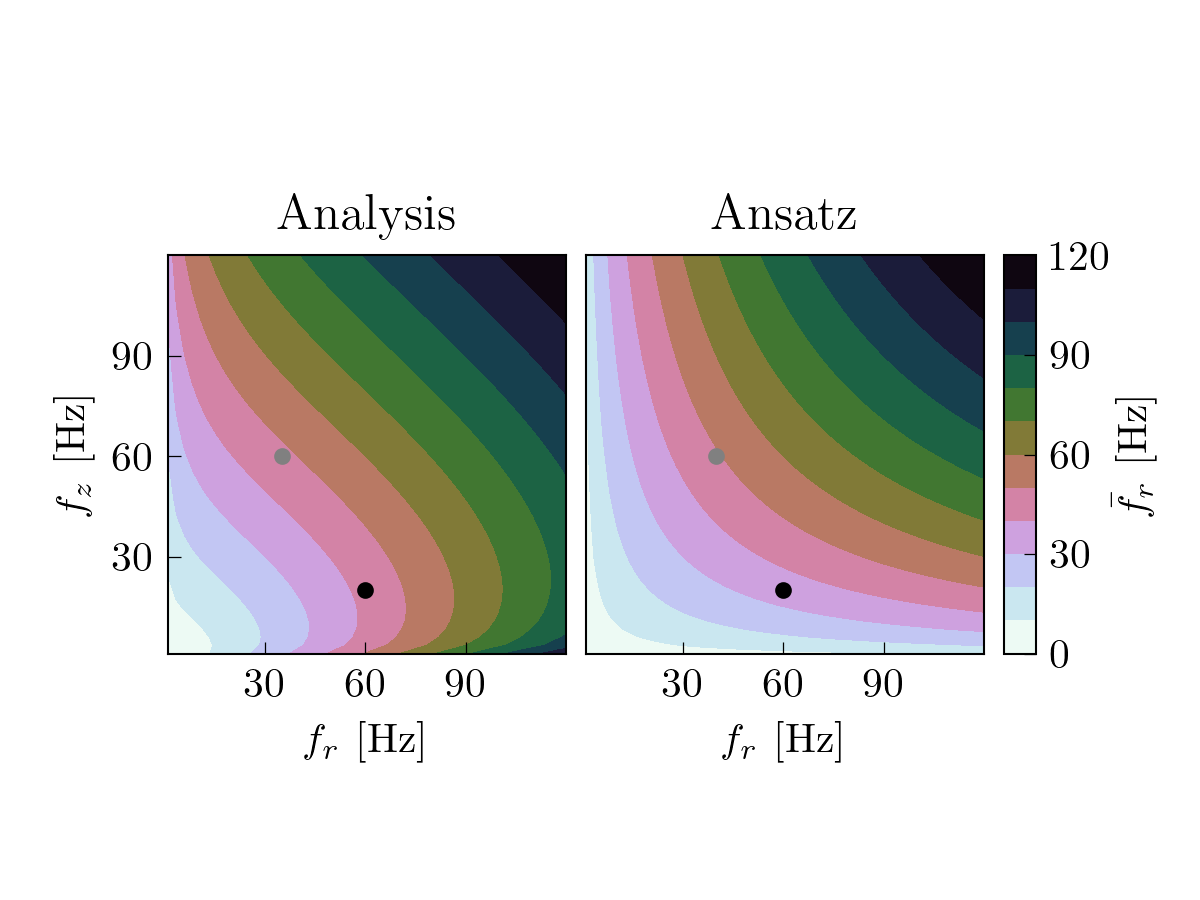}
    \vspace{-1.3cm}
    \caption{
        In color: Frequency $\bar{f}_r$ of the approximate trap as a function of the original trap $\Omega/(2\pi) = (f_r, f_z)$;
        Left: Analysis matching the asymptotic kinetic energies in the relevant direction;
        Right: Ansatz where both BECs have the same mean-field energy;
        Dots: Case studied in Sec.~\ref{sec:diffraction_axi-symm}}
    \label{fig:toy_frequencies}
\end{figure}

To find the second frequency $\bar{f}_r$ for the trap and lens of the axially symmetric BEC, we sample the parameter space $(f_r, f_z)$ and set $\bar{f}_z = f_r$. We solve the $\Lambda$-ODE and compute the asymptotic energies $E_r$ and $E_z$ from \eqref{eq:asymptotic_energy}. By interpolating and equating the energy in the direction of interest, $E_z(\bar{f}_r, \bar{f}_z = f_r) = E_r(f_r, fz)$, one finds $\bar{f}_r$.  The result for a wide range of parameters is plotted in Fig.~\ref{fig:toy_frequencies} (left).

If, on the other hand, only a rough estimate of the frequencies is needed, one might take the ansatz of an equal mean-field energy of the two BECs (mind that the energy due to the external trap is no longer part of the BEC after the switch-off), which is 
\begin{equation}
    gN \left\langle |\psi(\xbf, 0)|^2 \right\rangle =\frac{4}{7} \mu, \quad \mathrm{with} \quad  \mu = \frac{1}{2} \hbar \omega_\mathrm{m} \bar{R}_\mathrm{TF}^2 \propto \omega_\mathrm{m}^\frac{6}{5}.
\end{equation}
in the Thomas-Fermi regime.  We can therefore equate the geometric mean of the trapping frequencies, $\omega_\mathrm{m}$, or equivalently the determinants of $\Omega$ and $\bar{\Omega}$ resulting in
\begin{align}
    \Omega/(2\pi) &= \mathrm{diag}(f_r, f_r, f_z) \\
    \Rightarrow \bar{\Omega}/(2\pi) &= \mathrm{diag}(\bar{f}_r =\sqrt{f_r f_z}, \bar{f}_r f_r).
    \label{eq:trapping_frequencies}
\end{align}
The result of this ansatz with a wider range of parameters is plotted in Fig.~\ref{fig:toy_frequencies} (right).

From the comparison of the numerical analysis and the simple ansatz (left and right plot) we constitute
\vspace{5pt}
\begin{enumerate}[topsep=1ex,itemsep=1ex,partopsep=1ex,parsep=0ex, label=(\arabic*)]
    \item that (a) is symmetric, but (b) is not, which is an artifact of the different dimensionality of the radial and axial coordinate,
    \item both exhibit an approximate symmetry around the diagonal representing an istropic trap ($f_z=f_r$),
    \item differences in (a) and (b) are pronounced where the anisotropy is large ($f_r \ll f_z$ or vice versa), and
    \item the ansatz is good for moderate anisotropies, e.g. the $(60,20)\,\mathrm{Hz}$ model results in $\bar{f_r} \approx \SI{35}{\hertz}$ for for the analytical ansatz and $\SI{40}{\hertz}$ for the numerical analysis, respectively ($\approx 14\%$ error).
\end{enumerate}

\textit{During the lensing pulse} and after a sufficient expansion of the BEC, when $\lambda_i^2 \gg 1/\det(\Lambda)$, the right hand side of \eqref{eq:ode} can be neglected. This separates the equations for the different directions:
\begin{equation}
    \lambda_r (\partial^2_t \lambda_r + \omega^2_r \lambda_r) \mbeq \bar{\lambda}_z (\partial^2_t \bar{\lambda}_z + \bar{\omega}^2_z \bar{\lambda}_z)
    \label{eq:scaling_during_lens}.
\end{equation}
Given that the scaling functions at the start of the lens, $t=t_L$, are equal, $\lambda_r(t_L)=\bar{\lambda}_z(t_L)$ (which was guaranteed by choosing the right frequencies (see Fig.~\ref{fig:toy_frequencies})), setting $\bar{\omega}_z = \omega_r$ leads to the same expansion behavior in the directions of interest during the lens. 

Ultimately \textit{during the final free expansion phase}, the remaining mean-field energy leads to a departure of the two directions of interest, but by using the numerical analysis the corresponding scaling functions stay close over many seconds, as shown in Fig.~\ref{fig:expansion_toy_phys}.

\subsection{Mean expansion}
\label{sec:mean_expansion_prolate_oblate}
As an example, we compare the scaling matrices $\Lambda$ of an initially prolate BEC, $\Omega=2\pi\cdot[60,60,20]\,\si{\hertz}$ with an initially oblate BEC ($\bar{\Lambda}$) derived from the numerical analysis treatment above with the frequencies $\bar{\Omega} \approx 2\pi \cdot [40,40,60]\, \si{\hertz}$, which serves as a toy model to the 3D BEC in the presence of anharmonicities in one of the $\SI{60}{\hertz}$ directions. The scaling functions of the two models in the direction of interest, the solid lines  $\lambda_r$ and $\bar{\lambda}_z$ in Fig.~\ref{fig:expansion_toy_phys}, show a good agreement during the initial expansion phase (a) and grow faster than the dashed lines representing the orthogonal directions $\lambda_z$ and $\bar{\lambda}_r$, due to the stronger trapping. 

At the time of the lens, the two relevant scaling functions, $\bar{\lambda}_z$ and $\lambda_r$, are very similar and experience the same lens. The residual mean-field potential ($\propto 1/(\lambda_r^2 \lambda_z$)) is negligible compared to the lensing potential and \eqref{eq:scaling_during_lens} is a good approximation. The scaling functions stay close over many seconds. However, over very long evolution times of $\mathcal{O}(\SI{10}{\second})$ the mean field does become relevant. It is higher in the prolate BEC, where the final expansion rate is higher than in the oblate BEC. 

\subsection{Diffraction effects}
\begin{figure}
    \includegraphics[width=1\linewidth, left]{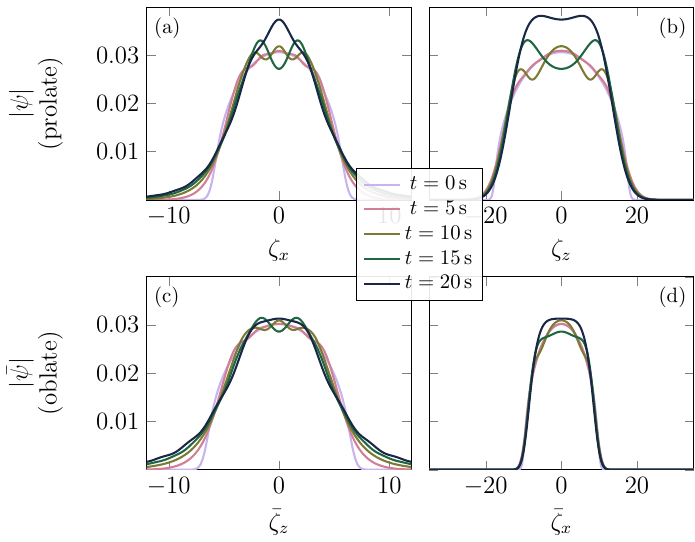}
    \caption{Time evolution of the initially prolate (a and b) and initially oblate (c and d) BEC over $\SI{20}{\second}$ using the scaling approach; The directions of interest (a) and (c) match qualitatively. }
    \label{fig:diffraction_toy_physical}
\end{figure}

In Fig.~\ref{fig:diffraction_toy_physical} we compare sections of the wave functions of the two BECs in comoving coordinates as they evolve in time. 
Our goal was to match the wave function in the direction of interest, the $\SI{60}{\hertz}$ direction with $\lambda_r$ and $\bar{\lambda}_z$. Comparing (a) and (c) they agree qualitatively: Their size is comparable and they exhibit similar diffraction effects. 
In particular, wave-like patterns near the center emerge, starting as a double-peak structure and eventually turning into a single peak. The edges of the initial wave function exhibit a strong curvature and are smoothened by the kinetic term, which makes the profile more Gaussian.

In physical coordinates the wave functions also agree quite well. Over the $\SI{20}{\second}$ evolution time, there is only a $\sim 10\%$ difference in size due to the matched scaling functions.

The wave function in the remaining directions $\zeta_z$ and $\bar{\zeta}_r$ ((b) and (d)) is initially much more confined in the oblate BEC (d), which comes from the higher trapping freuqencies, $\SI{40}{\hertz}$ versus $\SI{20}{\hertz}$. Diffraction effects in these directions originate in the collimated directions of interest as discussed in Sec.~\ref{sec:diffraction_axi-symm}.

We conclude that the outlined remapping of trapping and lensing frequencies suffices to approximate the time evolution of a BEC along one direction of interest. Adding anharmonicities in the following section benefits from this approximation.

%% file: 6anharmonic.tex
This section deals with the aberrations that arise due to anharmonicities of the lensing potential applied to the matter wave packet. More specifically, we focus on the case of a cubic anharmonicity. The content is partly based on the work of ref.~\cite{Zeller_2016}, where the analytical results were derived and quartic potentials were also considered. In the following, we present the key features, whereas a more extensive study will be provided in ref.~\cite{future_publication}.

To facilitate the comparison to experiments, we consider one-dimensional column densities (or marginals). They are obtained by taking the modulus square of the three dimensional wave function and by integration over two dimensions,
\begin{align}
    |\tilde{\psi}(x_1)|^2 &= \int_{-\infty}^\infty |\tilde{\psi}(\bm{x})|^2 \mathrm{d}x_2 \mathrm{d}x_3\\
    |\tilde{\psi}(k_1)|^2 &= \int_{-\infty}^\infty |\tilde{\psi}(\bm{k})|^2 \mathrm{d}k_2 \mathrm{d}k_3,
    \label{eq:marginal_momentum}
\end{align}
in the position- and momentum space, respectively. 

Continuing the previous section, we again compare initially prolate and initially oblate BECs. The focus is on the direction containing the anharmonicity, $x_\mathrm{anh.} = x$ in the former, and $x_\mathrm{anh.} = z$ in the latter ($x_2=y, x_3=z$ and $r^2=x_2^2 + x_3^2$ are the orthogonal directions, respectively). Note that the anharmonicity breaks the axial symmetry of the initially prolate BEC, but the axial symmetry is preserved in the initially oblate BEC. For an easier distintion we name them \textit{fully anisotropic BEC} and \textit{axially symmetric BEC} in this section. 

Furthermore, we compare the BEC to the (three-dimensional) TF approximation and to an initially Gaussian state with the size of the Thomas-Fermi radius in that direction, $\langle x_\mathrm{anh.}^2 \rangle_{\psi_\mathrm{Gauss}} = R^2_\mathrm{TF, anh.}$ that evolves freely (with no self-interaction). The latter case, for which fully analytical results can be obtained, as shown below, provides valuable insight into the expected features. 

All wave functions are compared in the comoving coordinates of the fully anisotropic model since a common coordinate is necessary, but the natural choice, the physical coordinates, is inconvenient for a comparison of different snapshots in time. Thus, for the axially symmetric BEC the following coordinate transformation needs to be performed:
\begin{equation}
    \psi_\Lambda(\zeta_\mathrm{aniso}) = \psi_\Lambda\left(\zeta_\mathrm{axi} \frac{\lambda_\mathrm{axi} a_\mathrm{axi}}{\lambda_\mathrm{aniso} a_\mathrm{aniso}}\right),
    \label{eq:mapping}
\end{equation}
and similarly for the initially Gaussian case.

\subsection{Initial state}
All wave functions start from the ground state of a harmonic trap. In accordance with the two previous sections, the trapping frequencies are $F_\mathrm{aniso}=[60,60,20]\,\si{\hertz}$ and $F_\mathrm{axi} = [40,40,60]\,\si{\hertz}$ for the fully anisotropic and axially symmetric BEC, respectively. The Thomas-Fermi state, which is three-dimensional, shares the frequencies of the fully anisotropic BEC. In the Gaussian state we neglect the mean field, and the wave function is separable, which makes it effectively one-dimensional. We choose to align it with the $\SI{60}{\hertz}$ direction. 
\begin{figure}
    \includegraphics[width=1\linewidth, left]{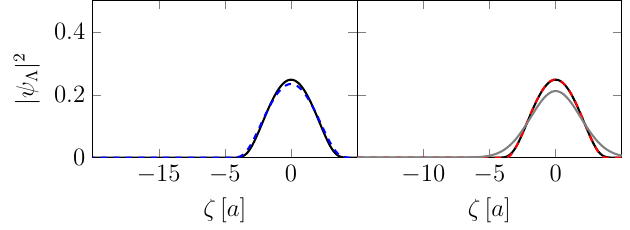}
    \caption{Position marginals of the fully anisotropic BEC (black) and axially symmetric BEC (blue) in their respective traps, the TF approximation (red) and Gaussian (grey); All $\psi_\Lambda$s are mapped to the (comoving) coordinates of the fully anisotropic BEC, see \eqref{eq:mapping}}
    \label{fig:marginal_ini}
\end{figure}

In general, marginals appear more rounded than the sections from earlier plots due to the integration. Fig.~\ref{fig:marginal_ini} (left) reveals that the density profile of the two BECs agrees very well, with only minor differences in the peak density. On the right hand side, the Gaussian state is a good estimate for the width and height of the density distribution, and the TF approximation fits the BEC almost perfectly.

\subsection{Lensing}
We extend the harmonic potential by a cubic part in one direction,
\begin{equation}
    V(x_\mathrm{anh.}, t) = \frac{1}{2} m \omega_\mathrm{anh.}^2(t) x_\mathrm{anh.}^2 \left(1 + \frac{x_\mathrm{anh.}}{\ell}\right),
    \label{eq:anharmonicity}
\end{equation}
and choose $\gamma = 0.11$ in the later \eqref{eq:gamma}, as done in ref.~\cite{Zeller_2016}, corresponding to a lenght scale of the anharmonicity of $\ell = \SI{853}{\micro\meter}$. The coordinate $x_\mathrm{anh.}$ stands again for either the $x$-direction of the fully anisotropic BEC, or the $z$-direction of the axially symmetric BEC. Both BECs are exposed to the full Hamiltonian.

\begin{figure}
    \includegraphics[width=1\linewidth, left]{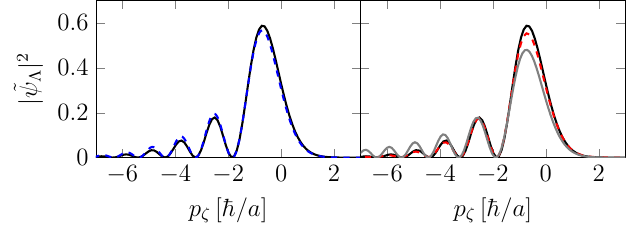}
    \caption{Momentum marginals right after the lens (at time $t_\mathrm{L}^+$). On the left we plot the exact numerical solutions for the fully anisotropic BEC (black) and the axially symmetric one (dashed blue). The plot on the right compares the semianalytical TF approximation (dashed red) and the analytical result for the Gaussian wave packet (grey) to the numerical solution for the fully anisotropic BEC (black).}
    \label{fig:momentum_all}
\end{figure}

The density distribution in position space after the lens (at time $t_\mathrm{L}^+:=t_\mathrm{L} + \Delta t_\mathrm{L}$) looks similar to Fig.~\ref{fig:marginal_ini}. However, the accumulated spatial phase manifests in momentum space (see Fig.~\ref{fig:momentum_all}), where we again compare one-dimensional marginals (\eqref{eq:marginal_momentum}).
The momentum variable employed there, $\bf{p}_\zeta$, is canonically conjugate to the rescaled position coordinate $\zetabf = \Lambda^{-1}\, \bf{x}$ and is related to the physical momentum by the inverse scaling $\bf{p}_\zeta = \Lambda^\mathrm{T}\, \bf{p}$ \cite{Roura_2014}.

Previous studies were based on a classical phase-space description neglecting the wave nature of the BEC \cite{Deppner_2021}. They found that diffraction effects due to anharmonic lenses manifest in an asymmetric density distribution with one off-center peak and smooth tails to the left and right. What we demonstrate here is that the wave nature of the BEC and quantum effects plays an important role: Besides the main peak of the density distribution, many additional peaks form to the left, which are an artifact of self-interference. Their relative height decreases by about a factor of three and the peak separation is slightly reduced for each subsequent peak. The axially symmetric BEC (blue) models the the structure of the fully anisotropic BEC (black) very accurately. The minima are almost at identical positions and only minor differences are visible in the height of the peaks. 

For the TF state and Gaussian, there is a convenient approximation: As long as the shape of the wave packet is approximately conserved during the lens, which is true for short lens durations, the kinetic part of the Hamiltonian can be neglected. The time evolution during the lens is fully captured by a spatially dependent phase factor and the time-evolution operator is
\begin{align}
    U_\mathrm{Lens} &= \exp\left(-\frac{i}{2} \frac{\omega_\mathrm{anh.}^2}{\omega_\mathrm{m}^2} \frac{a}{\ell} \zeta_\mathrm{anh.}^3 \int_{t_\mathrm{L}}^{t_\mathrm{L}^+} \lambda_\mathrm{anh.}^3 \mathrm{d}t'\right) \nonumber \\
    &\approx \exp \left( -\frac{i}{2\ell} m \omega_\mathrm{anh.}^2(t)\, x_\mathrm{anh.}^3 (t_\mathrm{L} - t_\mathrm{L}^+) \right)
    \label{eq:evolution_lens}. 
\end{align}
The first line takes the harmonic part of the potential into account via the scaling approach and has to be applied to $\psi_\Lambda$. For strong anharmonicities (small $\ell$) one can even neglect the harmonic part of the potential, which results in the second line and has to be applied in the physical coordinates. We apply this phase to the inital TF profile numerically to obtain the TF-based approximation (dashed red). Its accuracy to predict the fully anisotropic BEC is on a level similar to that of the axially symmetric BEC.

The Gaussian also provides a good representation of the position of the minima, and a first estimate for the first few peaks. The advantage is that an analytical expression exist, which allows a quick access to aberration features and helps to verify numerical simulations. The wave function in momentum space is given by $\tilde{\psi}(p, t)$ with
\begin{equation}
    \tilde{\psi}(p, t) = \left(\frac{32\pi \sigma_x^2}{\hbar^2}\right)^{\frac{1}{2}} \mathcal{A}_\mathrm{c} \left(\pm \frac{2\sigma_x p}{\hbar}, \gamma, \epsilon \right)
    \label{eq:gaussian_momentum},
\end{equation}
where the lensing parameter $\epsilon$ controls the deviation from perfect collimation (corresponding to $\epsilon = 0$). The complex-valued Airy-Gauss convolution integral $\mathcal{A}_\mathrm{c} (u)$ is connected to the standard Airy function through the following relation:
\begin{equation}
    \mathcal{A}_\mathrm{c}(u; \gamma, \epsilon) = \gamma^{\frac{1}{2}} e^{-\frac{\gamma}{3}} e^{\gamma\, \beta(u)} \mathrm{Ai}\big(\beta(u) \big),
\end{equation}
which holds for perfect collimation, but is readily extended to the general case by replacing $\gamma \xrightarrow[]{} \gamma (1 + i\epsilon)$ in the two exponents.
The function $\beta(u)$ is defined as
\begin{equation}
    \beta(u) = \gamma^\frac{1}{2} \left(u + (1 + i\epsilon)^2 \gamma^\frac{3}{2} \right),
\end{equation}
where the parameter $\gamma$, which characterizes the strength of the anharmonicity, is given by
\begin{equation}
    \gamma = \frac{1}{4\sigma_x^2} \left( \frac{3}{2\ell} \frac{m}{\hbar} \int_{t_\mathrm{L}}^{t_\mathrm{L}^+} \omega^2(t') \mathrm{d}t' \right)^{-\frac{2}{3}}
    \label{eq:gamma}.
\end{equation}
Further details can be found in refs.~\cite{Zeller_2016} and \cite{future_publication}.

\subsection{Time-of-flight measurements}
Over time, the expansion translates the features of the momentum distribution to position space. While the numerical simulations of both BECs are again based on the full Hamiltonian, it is also interesting to consider a couple of cases where analytical (or semi-analytical) results can be obtained.
The first case corresponds to a Gaussian initial state that evolves freely (with no self-interaction) before and after the lens.
The free-evolution operator takes a particularly simple form in momentum representation:
\begin{equation}
    U_\mathrm{free}(t) = \exp \left( -\frac{i}{\hbar} \frac{\bm{p}^2}{2m} t \right) 
    \label{eq:free_evolution} .
\end{equation}
Applying such an evolution operator for a time $t_\mathrm{tof}$ to the analytical expression in \eqref{eq:gaussian_momentum} and performing the inverse Fourier transform, one obtains the following result for the wave function in position representation at a detection time $t_\mathrm{det} = t_\mathrm{L}^+ + t_\mathrm{tof}$:
\begin{align}
    \psi(x, t_\mathrm{det}) &= (8\pi)^{\frac{1}{4}} \left(\frac{-i}{x_\mathrm{tof}}\right)^{\frac{1}{2}} 
    \exp\left(i\frac{x^2}{4\epsilon_\mathrm{of}x^2_\mathrm{of}}\right)
    \nonumber \\ & \qquad\qquad\qquad\ \times\,
    \mathcal{A}_c\left(\frac{x}{x_\mathrm{tof}}; \gamma, \epsilon - \epsilon_\mathrm{tof}\right)
    \label{eq:gaussian_position} ,
\end{align}
where we introduced the two abbreviations
\begin{equation}
    x_\mathrm{tof} = \frac{\hbar t_\mathrm{tof}}{2m\sigma_x}, \quad
    \epsilon_\mathrm{tof} = \frac{\sigma_x}{x_\mathrm{tof}}.
\end{equation}
This case is particularly valuable because fully analytical results exist and the free evolution before and after the lens is treated exactly. Moreover, for typical parameters of interest, \eqref{eq:evolution_lens} constitutes an excellent approximation of the evolution during the lens, which leads to \eqref{eq:gaussian_momentum}.

Although the results for the Gaussian case can be applied to the study of the thermal cloud of non-condensed atoms \cite{future_publication}, it can only provide a qualitative description for the BEC, where the mean-field interaction plays an essential role. In that case, semi-analytical results can be obtained by extending the time-dependent TF approximation. More specifically, one makes use of the scaling approach introduced in Sec.~\ref{subsec:scaling} and takes \eqref{eq:time-dependent_thomas-fermi} as an approximate expression for $\psi_\Lambda (\zetabf,t)$ at the time $t_\mathrm{L}$, when the lens is applied. The evolution during the lens is governed by \eqref{eq:gpe_rescaled} with an additional term that accounts for the anharmonic part of the lensing potential, \eqref{eq:anharmonicity}, and it can be well approximated by the time-evolution operator in \eqref{eq:evolution_lens}. If the BEC is sufficiently dilute by the time the lens is applied, one can neglect the term inversely proportional to $(\det\Lambda)$ in \eqref{eq:gpe_rescaled} for the subsequent evolution after the lens, which then leads to the time-evolution operator
\begin{equation}
    U_\mathrm{TF}(t) = \exp \left( -\frac{i}{2} \nabla_\zeta \left[ \int_{t_\mathrm{L}^+}^t \Lambda^{-2} \mathrm{d}t' \right] \nabla_\zeta \right) .
\end{equation}

\begin{figure}
    \includegraphics[width=1\linewidth, left]{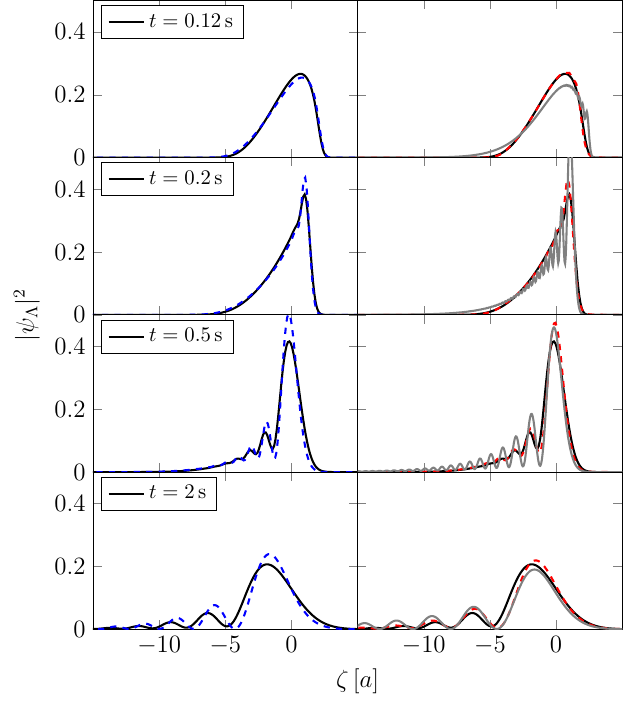}
    \caption{Position marginals after different times of flight. On the left we plot the exact numerical solutions for the fully anisotropic BEC (black) and the axially symmetric one (dashed blue). The plot on the right compares the semianalytical TF approximation (dashed red) and the analytical result for the Gaussian wave packet (grey) to the numerical solution for the fully anisotropic BEC (black).}
    \label{fig:tof_all} 
\end{figure}

Similarly to \eqref{eq:free_evolution}, $U_\mathrm{TF}(t)$ takes a simple form in momentum representation. Therefore, one should first obtain $\tilde{\psi}_\Lambda (\bm{p}_\zeta,t_\mathrm{L}^+)$ by calculating the Fourier transform of the product $U_\mathrm{Lens}(\zetabf)\, \psi_{\Lambda,\mathrm{TF}}(\zetabf)$, with $U_\mathrm{Lens}(\zetabf)$ given by the first equality in \eqref{eq:evolution_lens}.
Then one can multiply the result by $U_\mathrm{TF}(t_\mathrm{det})$ in momentum representation and finally compute the inverse Fourier transform to get $\psi_\Lambda (\zetabf,t_\mathrm{det})$. Thus, obtaining the wave function in position representation involves the calculation of just a single FFT for each detection time $t_\mathrm{det}$. The results for the corresponding 1D marginals of $|\psi_\Lambda|^2$ are plotted as dashed red curves in Fig.~\ref{fig:tof_all}, where they are compared to the exact numerical results and to the Gaussian case for different times of flight.

After the lens, the state becomes asymmetric first, develops the main peak and later the side peaks. The position marginals resemble the momentum marginals after a few seconds.
These peaks are the result of self-interference and are directly linked to the wave nature of the BEC. In contrast, they are absent in simulations based on an ensemble of classical particles \cite{Deppner_2021}, which correspond to a geometric-optics approximation of the matter-wave dynamics. Indeed, it can be shown that the geometric-optics approximation to the Schr\"odinger wave equation is equivalent to the Hamilton-Jacobi equation for a classical particle \cite{Lanczos_2012}.

The axially symmetric BEC and the TF-based approximation have all the characteristics of the fully anisotropic BEC and exhibit a similar time evolution. They are even sufficient for a first rough quantitative estimate. The Gaussian agrees at late times, but undergoes a slightly different time evolution.

\begin{figure}
    \includegraphics[width=1\linewidth, left]{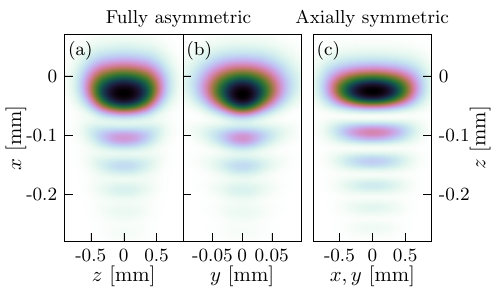}
    \caption{2D position marginals of the fully anisotropic BEC (a and b) and the axially symmetric BEC (c) at t=\SI{1}{\second}. Notice that we have changed the scaling of the horizontal axis in (a) and (c), while the aspect ratio is preserved in (b).}
    \label{fig:2d_marginal}
\end{figure}

For reference, we provide a two-dimensional marginal,
\begin{equation}
    \psi(x_1, x_2)|^2 = \int_{-\infty}^\infty |\psi(\bm{x})|^2 \mathrm{d}x_3,
\end{equation}
of the fully anisotropic BEC (a and b) and axially symmetric BEC (c) in Fig.~\ref{fig:2d_marginal}, which would be experimentally obtained by absorption imaging.
\\

To compare the effects of the anharmonic lens, the directions containing the anharmonicity are aligned. The peak separation is similar between the two BECs over the entire evolution (not only at $\SI{1}{\second}$ as shown) due to the similar expansion in that collimated direction. The other directions are not collimated by the lens and the BEC is accordingly wider (a and c) as indicated by the different scaling of the horizontal axes in the figure. We chose a separate color grading for each subplot a better contrast. If one wanted to compare the colors relatively, the aspect ratio needs to be considered. The fully anisotropic BEC is the smallest and has the highest column density in (b) (axial columns of a cigar). It is elongated in (a), where the column density is the lowest (radial columns of a cigar). The axially symmetric BEC in (c) looks the same in both directions and has an intermediate column density (radial columns of a pancake). 

%% file: 7conclusion.tex
In this paper, we have provided a detailed description of key effects in matter-wave lensing of BECs, including diffraction effects due to the finite size of the BEC, and aberrations caused by anharmonic lensing potentials.

Diffraction effects occur if the BEC is sufficiently dilute -- so that the mean field is negligible -- when the far-field limit has not been reached yet. In this intermediate ``diffraction regime'', deviations from the Thomas-Fermi profile can be substantial. The effect is more pronounced with low atom numbers ($N \lesssim 10^5$), where TF is a suboptimal approximation, but also with high atom numbers and a good collimation over long times, as will be needed for high-precision measurements. The associated features in the wave function can evolve over many seconds, especially in BECs without spherical symmetry. Indeed, in anisotropic configurations the mean field can dilute in one or two directions while the other direction is well collimated, resulting in a very good collimation along one direction with completely negligible mean-field effects. Finite-size effects along that direction can then evolve for tens of seconds.

The aberrations associated with a cubic anharmonicity of the lensing potential involve the appearance, besides the main density peak, of side peaks with diminishing height, that form a long tail.  These peaks are the result of self-interference. Distortions also appear in simulations of a classical ensemble of particles \cite{Deppner_2021}, which  can be understood as a geometric-optics approximation of the matter-wave dynamics, but the fringes reported here are a unique feature of the full quantum description. These effects are worth studying in their own right, and a more extensive analysis will be provided in ref.~\cite{future_publication}. Fully analytical results can be obtained for an initially Gaussian wave packet that evolves freely (with no self-interaction). Although they agree qualitatively with the exact numerical results for a BEC, no mean-field effects are taken into account. These are included in a semi-analytical treatment that extends the time-dependent Thomas-Fermi approximation and provides a closer quantitative agreement.

The numerical results for an axially symmetric BEC show fairly good agreement with the fully anisotropic case and can serve as a convenient alternative to a fully anisotropic simulation when the main anharmonicities of the lensing potential are along a single direction. This provides a simpler way of modeling BECs in an atom chip, including the effects of anharmonicities. The presented numerical solver relies on the Hankel transform, which takes axial symmetry into account at the base level and reduces computational demand. To stabilize the integrator, we added a smoothing of the wave function at small radii. To the best of our knowledge, this is the first application of a split-operator scheme with Hankel transforms to the computation of the time evolution of a BEC. 

More generally, we have introduced dimensional reduction methods for symmetric configurations that reduce the computational effort for isotropic and axially symmetric BECs to one- and two-dimensional numerical problems, respectively. All integrators have been compared and validated in the case of spherically symmetric BECs. We have also found excellent agreement between two- and tree-dimensional codes in the case of axial symmetry.

There are further aspects that will be investigated in future work:
Firstly, a more detailed study of anharmonic lenses, including a full derivation of the analytical expressions given above and for higher-order anharmonicities.
Secondly, the effects of matter-wave lensing on the thermal cloud of non-condensed atoms.
Thirdly, although we have considered that the lensing potential is turned on and off instantaneously, in realistic settings with magnetic fields there are some finite ramp-up and ramp-down times for the currents, which lead to time-dependent trap frequencies and principal axes of the lensing potential.
Finally, the impact that the diffraction effects and aberrations in the initial state of an atom interferometer have on the interferometric measurement will be analyzed as well.

%% file: 8appendix.tex
\section{Solving the $\Lambda$-ODE}
\label{sec:lambda_ode}
Although \eqref{eq:ode} is a simple matrix-valued-, or set of coupled ODEs, the dynamic range in time scales can push off-the shelf integrators to their limits in terms of flexibility. Here, we outline how the entire evolution time of tens of seconds is computed efficiently while still resolving the lensing pulse, which typically takes a fraction of a millisecond. 

The main issue with this equation is in its overlayed processes, which involve multiple time scales. One of them is the free expansion after the trap release, where most of the change occurs initially over $\mathcal{O}(\SI{10}{\milli\second})$. After that, $\dot{\Lambda}$ asymptotes towards a constant, which relaxes the reqirements on the integrator. The other scales are the lensing pulse, which is of $\mathcal{O}(\SI{1}{\micro\second})$ and the long-term evolution of $\mathcal{O}(\SI{10}{\second})$. Off-the-shelf integrators usually do not have enough flexibility to resolve both while keeping the computational effort small. Splitting the lensing scheme into those three sequences, solving each sepearately with their own accuracy settings and appending the results is an option. But a simpler method, very similar to the PDE-solver outlined in the next section, even using the same metric (\eqref{eq:metric}), can do the trick. It prevents the integrator to skip over the lens with too large of a time step by including the turn on/off of the trap as events:

\begin{algorithm}[H]
    \begin{algorithmic}
        \State $\Delta t \gets \Delta t_\mathrm{ini}$
        \State $t \gets 0$
        \State tol $\gets$ tolerance 
        \State $t_\mathrm{events} \gets$ event times
        \For{$t_\mathrm{event} \, \mathrm{in} \, t_\mathrm{events}$}
            \While{$t < t_\mathrm{event}$}
                \State $\Lambda_1(t+\Delta t) \gets U(t, \Delta t) \Lambda(t)$
                \State $\Lambda_2(t+\Delta t) \gets U(t+\Delta t/2, \Delta t/2) U(t, \Delta t/2) \Lambda(t)$
                \If{$||\Lambda_1 - \Lambda_2|| \leq \mathrm{tol}$} 
                    \State $\Lambda(t) \gets \Lambda_2(t+\Delta t)$
                    \State $t \gets t+\Delta t$
                    \State $\Delta t \gets \Delta t_\mathrm{new}$
                \ElsIf {$||\Lambda_1 - \Lambda_2|| > \mathrm{tol}$} 
                    \State $\Delta t \gets \Delta t_\mathrm{new}$
                \EndIf
            \EndWhile
        \EndFor
    \end{algorithmic}
\end{algorithm}


\section{Solving the Gross-Pitaevskii equation}
\label{sec:numerical_tools}
There is no analytic solution to \eqref{eq:gpe_rescaled}, because the Hamiltonian is non-autonomous (or time dependent), in this case through the mean field, and separating the time variable is not possible. Writing down a formal solution $\psi(t) = T e^{-i\int dt' H(\psi,t')} \psi(0)$ with the time-ordering operator $T$ displays the issue, but does not help in finding a solution. A method to solve the GPE approximately is outlined in the following.

\subsection{Split-operator method}
\label{subsec:operator_splitting}
A common and efficient way to solve for the time evolution of this equation is to split the Hamiltonian into kinetic and potential parts, $H=H_\mathrm{kin} + H_\mathrm{pot}$. We solve $i\partial_t \psi(t) = H_\mathrm{kin} \psi(t)$ (autonomous) and $i\partial_t \psi(t) = H_\mathrm{pot}(t) \psi(t)$ (non-autonomous) individually for small time steps $\Delta t$, where $H_\mathrm{pot}(t_i<t<t_i+\Delta t)\approx\text{const.}$. That allows us to exponentiate $H_\mathrm{kin/pot}$ and construct unitary time-evolution operators $U_\mathrm{kin}(\Delta t)$ and $U_\mathrm{pot}(t, \Delta t)$ to iteratively propagate the wave function. 

Applying $U_\mathrm{pot}$ to a wave function means point-wise multiplication in position space, whereas $H_\mathrm{kin}$ is a point-wise multiplication in momentum space, and the Laplacian is just $\Delta = -\bm{k}^2$. A consecutive application of the time-evolution operators with suitable prefactors is called a splitting scheme. The simplest one is $e^{-iH't} = e^{-iH_\mathrm{kin}\Delta t} e^{-iH_\mathrm{pot}\Delta t}$, the so called \textit{Lie-Trotter} splitting with the prefactors $(1,1)$. Notice that this is just an approximation to the actual Hamiltonian, $H'\approx H$, given by the Baker-Campbell-Hausdorff formula, and the error is $\mathcal{O}(\Delta t^2)$ for this splitting scheme. A simple extension is the \textit{Strang} splitting,
\begin{equation}
    \psi(t+\Delta t) = U_\mathrm{kin}\left(\frac{\Delta t}{2}\right) U_\mathrm{pot}(t, \Delta t)U_\mathrm{kin}\left(\frac{\Delta t}{2}\right) \, \psi(t),
    \label{eq:strang}
\end{equation}
with splitting coefficients (1/2,1,1/2), and an error $\mathcal{O}(\Delta t^3)$.
Splitting schemes of various order and accuracy have been gathered by Auzinger et al. \cite{Auzinger_Koch}. In principle, higher-order schemes are more accurate, allow for larger time steps and therefore require fewer time steps to solve \eqref{eq:gpe_rescaled}. In practice, however, errors from the fact that $H_V\neq \mathrm{const.}$ limit the accuracy.

\subsection{Adaptive time step}
Setting a constant time step $\Delta t$ is the simplest way to propagate \eqref{eq:strang}. However, it is not very efficient or accurate. Instead, we follow Auzinger et al. \cite{Auzinger_2016} and compare the wave functions $\psi_1$ and $\psi_2$ computed by two integration schemes, e.g. Lie-Trotter and Strang propagated by their respective unitary time evolution operators $U_1$ and $U_2$, to obtain an error estimate using the norm $|| \psi_1 - \psi_2 ||$. Based on that, we set the next time step $\Delta t$ through a metric
\begin{equation}
    \Delta t_\mathrm{new} = \Delta t \min\left(\alpha_\mathrm{max}, \max\left(\alpha_\mathrm{min}, \frac{\alpha \, tol}{||\psi_1 - \psi_2||}\right)^\frac{1}{3}\right).
    \label{eq:metric}
\end{equation}

The wave function $\psi(t)$ is only updated by $\psi_2(t)$ (from the more accurate propagator $U_2$) and the current time is moved forward one time step if the tolerance is met. Otherwise, the calculation is repeated with a smaller time step guaranteed by \eqref{eq:metric}. The metric can also grow quickly to speed up the computation, if the time evolution of $\psi(t)$ is slow and the two solutions $\psi_1$ and $\psi_2$ are close. The algorithm is shown below. 
\begin{algorithm}[H]
    \begin{algorithmic}
        \State $\Delta t \gets \Delta t_\mathrm{ini}$
        \State $t \gets 0$
        \State tol $\gets$ tolerance 
        \State $t_\mathrm{fin} \gets$ final time
        \While{$t < t_\mathrm{fin}$}
            \State $\psi_1(t+\Delta t) \gets U_1(t, \Delta t) \psi(t)$
            \State $\psi_2(t+\Delta t) \gets U_2(t, \Delta t) \psi(t)$
            \If{$||\psi_1 - \psi_2|| \leq \mathrm{tol}$} 
                \State $\psi(t) \gets\psi_2(t+\Delta t)$
                \State $t \gets t+\Delta t$
                \State $\Delta t \gets \Delta t_\mathrm{new}$
            \ElsIf {$||\psi_1 - \psi_2|| > \mathrm{tol}$} 
                \State $\Delta t \gets \Delta t_\mathrm{new}$
            \EndIf
        \EndWhile
    \end{algorithmic}
\end{algorithm}

\subsection{The Fast Fourier Transform (FFT)}
\label{subsec:FFT}
Using the FFT involves two spaces, indicated by $x$ and $k$ in the following. Both spaces are discretized equidistantly--the nodes in position space are $x_i = \Delta x \cdot i = L / (N-1) \cdot i$ with $L$ being the box size and $N$ the number of nodes. In momentum space the nodes are $k_j = \Delta k \cdot i - k_\mathrm{max} / 2$. In contrast to the $x$-space where the center is arbitrary, the nodes in $k$-space are centered around zero and must specifically include the origin $k_0=0$, which contains the information on the normalization of the wave function $\psi(k_0) = \sqrt{\langle \psi | \psi \rangle}$. The Nyqist theorem relates the two reciprocal spaces through the product $\Delta x k_\mathrm{max} = 2\pi$, or equivalently $\Delta k = 2\pi/L$ with $k_\mathrm{max} = (N-1)\Delta k$.

The FFT is based on the discrete version of the Fourier transform (DFT):
\begin{equation}
    \mathcal{F}\psi(x) = \tilde{\psi}(k_j) = \sum_{i=0}^{N-1} e^{-ik_jx_i} \psi(x_i),
    \label{eq:fourier_transform}
\end{equation}
which can be thought of as a matrix-vector multiplication $A_{ij}\psi^j$ of the  full $N\mathrm{x}N$ matrix containing complex exponentials with the discretized wave function $\psi^j$. This takes in principle $\mathcal{O}(N^2)$ operations. Cooley and Tukey found a more efficient algorithm by noting that many of the multiplications are redundant \cite{Cooley_Tukey}. They reduced the total number of operations to $\mathcal{O}(N\mathrm{log}N)$ (with $N$ a power of 2). This algorithm allows for an efficient computation of the kinetic sub-Hamiltonian $i\partial_t \psi(x_i) = -1/2 \Delta \psi(x_i)$, since in Fourier space this equation reduces to a simple eigenvalue problem $i\partial_t \tilde{\psi}(k_j) = 1/2 k_j^2 \tilde{\psi}(k_j)$. 

\subsection{The Discrete Sine Transform (DST)}
In some cases below, we will only be interested in parity-odd functions, $f(x)=-f(-x)$. To preserve this symmetry, the wave function can be expanded in sine functions instead of complex exponentials:
\begin{equation}
    \tilde{\psi}(k_{j-1}) = \sum_{i=0}^{N-1} \sin{(k_jx_i)} \psi(x_i),
\end{equation}
which reduces the grid size and compute time to $\sim 1/2$. There are eight DST types--four distinctions come from the parity around the leftmost and rightmost grid point and four more distinctions from the implicit or explicit inclusion of those boundary points. Details on the type used in this article will be given in Sec.~\ref{sec:dimensional_reduction_1d}, where we assume a spherically symmetric potential, $V(\xbf) = V(r)$, which factorizes the wave function. We compute the time evolution of the nontrivial radial part of the wave function, $\psi(r, t)$.

\subsection{The Fast Hankel Transform (FHT)}
\label{subsec:FHT}
Experimental setups with cold atoms often exhibit axially symmetric potentials of the form $V(\xbf) = V(r) + V(z)$ (independent of $\theta$), which factorizes the wave function into $\psi(\xbf) = \psi(r)\psi(z)$. With that in mind, we construct a numerical scheme to efficiently compute the ground state of a BEC inside this potential and to simulate the expansion dynamics including a matter-wave lens. 

When constructing the grid in cylindrical coordinates $(r,z)$, the Laplacian can be decomposed into radial and longitudinal parts and neglecting the angular dependence reads $\Laplace = \Laplace_r + \Laplace_z = (1/r) \partial_r r \partial_r + \partial_z^2$. The radial part can be transformed into an algebraic equation through the Hankel transform, which is commonly defined as
\begin{equation}
    \mathcal{H}\psi(x) = \tilde{\psi}(k) = \int_0^\infty \psi(r) J_\mu(kr) k \, dr,
    \label{eq:hankel_transform}
\end{equation}
where $J_\mu(kr)$ is the  Bessel function of the first kind of order $\mu$, and we are only interested in $J_0$, which is independent of the azimuth angle. 

Talman and Hamilton (\cite{Talman_1978}, \cite{Hamilton_2000}) introduced the FFTlog algorithm, which brings the speed of conventional FFTs to the Hankel transform. The idea goes as follows: Define a new grid $(\rho_i, \kappa_i), \, i={1,...,N}$, which depends on the physical coordinates logarithmically,
\begin{align}
    r_i = r_1 e^{\rho_i}, \quad k_i = k_1 e^{-\kappa_i} \nonumber \\
    \rho_i = \ln{\frac{r_i}{r_1}}, \quad \kappa_i = \ln{\frac{k_1}{k_i}}.
\end{align}
Note that there is no analog to the Nyquist theorem in this basis. Instead, the product $r_i k_{N-i} = offset$ is an additional free parameter, which we use to ensure periodicity of the wave function in $\kappa$-space. If the $\rho$ grid is fixed, only the $offset$ needs to be chosen to get to the $\kappa$ grid. In this logarithmic grid the Hankel transform is
\begin{align}
    \tilde{\psi}(k_1 e^{-\kappa_i}) &= \sum_{i=1}^N \psi(r_1 e^{\rho_i}) J_\mu(k_1 r_1 e^{\rho_i - \kappa_i}) \, \Delta r \\
    &= \sum_{i=1}^N \psi'(\rho_i) J'_\mu(\rho_i - \kappa_i) \, \Delta r.
    \label{eq:hankel}
\end{align}
Using the redefinition of the wave function and Bessel function in the second line, this is a convolution-type integral. Application of the convolution theorem leads to 
\begin{equation}
    \mathcal{H}\psi(k_1 e^{-\kappa_i}) = \mathcal{F}^{-1}\{\mathcal{F}[\psi(r_1 e^{\rho_i})]\cdot \mathcal{F}[J_\mu(k_1 r_1 e^{\rho_i-\kappa_i})]\}.
    \label{eq:hankel_trafo}
\end{equation}
An algebraic form of $\mathcal{F}[J_\mu(kr)]$ exists such that only a pair of Fourier transforms needs to be computed. We can implement those Fourier transforms as FFTsand the Hankel transform based on this FFTlog algorithm therefore inherits the numerical complexity $\mathcal{O}(N\mathrm{log}N)$.


\section{Dimensional reduction to 1D}
\label{sec:dimensional_reduction_1d}
\begin{figure}
  \includegraphics[width=\linewidth, left]{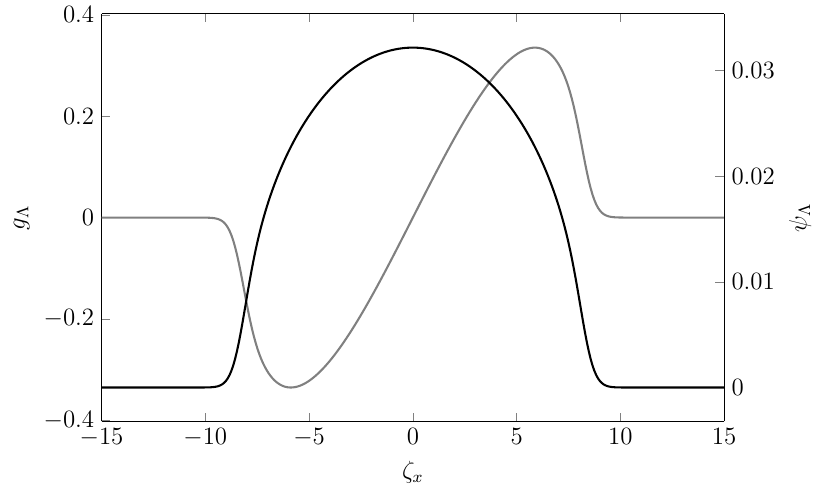}
\caption{Parity even continuation of the wave function $\psi_\Lambda$ (\eqref{eq:gpe_rescaled}) across the origin and rescaled, parity-odd wave function $g_\Lambda$ (\eqref{eq:gpe_isotropic}) to avoid mixed terms (i.e. $r\partial_r$) in the Laplacian }
\label{fig:odd_parity}
\end{figure}

In spherical coordinates, the Laplacian contains products of $r$ and $\partial_r$ (\eqref{eq:rescaling_isotropic}). We could switch from momentum to position space in between those factors and solve each in the preferred basis. However, there is a more efficient way. With a simple rescaling of the wave function we can eliminate mixed terms, which saves one pair of transforms and reduces the computational effort:
\begin{equation}
    \Delta \, \psi(r) = \frac{1}{r^2} \partial_r r^2 \partial_r \psi(r) = \frac{1}{r} \partial^2_r f(r), \quad \psi(r) = \frac{f(r)}{r}.
    \label{eq:rescaling_isotropic}
\end{equation}
Note that the prefactor $1/r$ appears in all terms inside the GPE and can be dropped. To arrive at a bounded Laplacian, we choose a smooth continuation across the origin with 
\begin{equation}
    g(x) = \begin{cases}
        f(x) & \mathrm{for} \, x\geq0\\
        -f(-x) & \mathrm{for} \, x<0
    \end{cases}
\end{equation}
The continuation of the original wave function, $\psi(-x)=\psi(x)=\psi(r)$, is even around the origin (Fig.~\ref{fig:odd_parity}, black line), so the rescaled wave function $g(x)$ will be odd (grey line). The same procedure of rescaling and continuation can be applied within the scaling approach.

It is important to keep the normalization of $\psi$, as the original wave function enters the Hamiltonian, i.e. $1 = \langle \psi | \psi \rangle = \int \mathrm{d}x J |g|^2$ with the Jacobian $\quad J = 2\pi \, \zeta_x^2$. The GPE (\eqref{eq:gpe}) is therefore modified to a radially symmetric version
\begin{align}
    i\partial_t g_\Lambda &= \left\{ \frac{1}{\lambda^2} \left[ -\frac{1}{2} \partial^2_{\zeta_x}\right] \right. \nonumber \\
    &\left. + \frac{1}{\lambda^3} \left[ \frac{1}{2} \omega^2(t_0) \zeta_r^2 + gN\left|\frac{g_\Lambda}{\sqrt{2\pi} \zeta_x}\right|^2 - \mu \right]\right\} g_\Lambda
    \label{eq:gpe_isotropic}
\end{align}

Including the origin, $x=0$, of the inverse transformation $g_\Lambda(x) \xrightarrow[]{} \psi_\Lambda(x) = g_\Lambda(x)/(\sqrt{2\pi}x)$ is possible analytically by using a limit, $\psi_\Lambda(0) = \lim_{x\xrightarrow[]{} 0} g_\Lambda / (\sqrt{2\pi}x)$. Numerically however, this is undefined. Additionally, the transformation is fragile \textit{around} the origin in the sense that any small error coming from the finite floating point precision is amplified. A manifestly symmetric grid (and antisymmetric wave function) is imperative. We have two options for choosing a grid: Option 1) Use the FFT with an even number of grid point, which excludes the orgin, $x=[-L/2, ..., -\Delta x/2, \Delta x/2, ..., L/2]$; Option 2) A DST of type 1 with $x=[\Delta x, ..., L/2 - \Delta x]$, which includes the left half of the grid \textit{implicitly}, making it twice as efficient, and manifestly parity odd. The points $x=0$, $x=L/2$ are are also implicitly part of the algorithm and the wave function there vanishes exactly.


\section{Dimensional reduction to 2D}
To further reduce the computational demand, we want to avoid terms mixing $r$ and $\partial_r$ in the Laplacian, which naturally appear in cylindrical coordinates. To that extent, we start with a simple rescaling of the wave function akin to the isotropic case in Sec.~\ref{sec:dimensional_reduction_a}. This rescaling turns out to be unstable, but it is nontheless useful to explain the procedure and rule it out future implementations. After that a method based on the Hankel transform is outlined in Sec.~\ref{sec:dimensional_reduction_b}. In and of itself this method is not new, but its application to solving the GPE has not been documented and requires additional steps.

\subsection{Dimensional reduction A: Simple rescaling}
\label{sec:dimensional_reduction_a}
We can introduce a rescaling of the wave function similar to \eqref{eq:rescaling_isotropic} to disentangle the Laplacian and make the split operator method more efficient,
\begin{equation}
    \Delta_{\mathrm{2D}} \, \psi(r) = \frac{1}{r} \partial_r r \partial_r \psi(r) = \frac{1}{\sqrt{r}} \left( \partial^2_r + \frac{1}{4r^2} \right) \psi', \quad \psi = \frac{\psi'}{\sqrt{r}}.
    \label{eq:sqrt_rescaling}
\end{equation}

\begin{figure}[!htb]
    \includegraphics[width=1\linewidth, left]{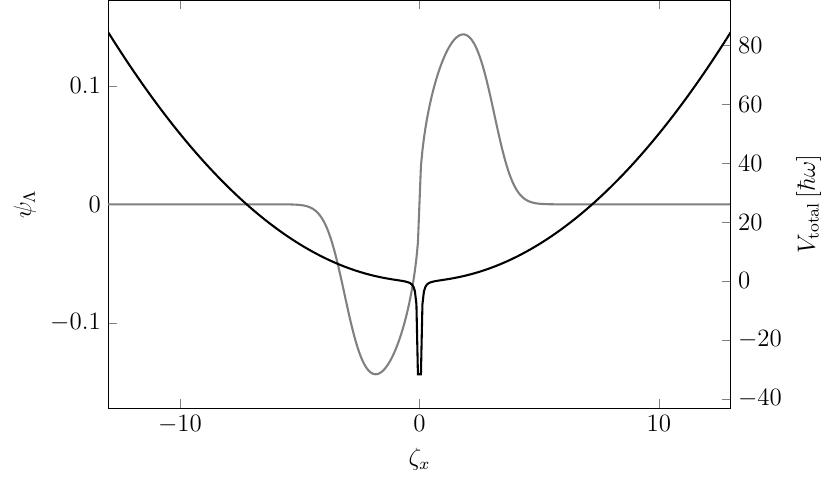}
    \caption{Wave function (grey) and total potential (black) with the simple rescaling of the radial coordinate (\eqref{eq:sqrt_rescaling}) in an axially symmetric configuration to simplify the Laplacian}
    \label{fig:rescaling_a}
\end{figure}

However, two problems arise: Firstly, the rescaling is $\propto \sqrt{r}$, and so the wave function $\psi$ has a divergent derivative at the origin (Fig.\ref{fig:rescaling_a}(grey))--an unfavorable property when expanding the wave function in a Fourier basis. Secondly, the rescaling gives rise to an additional term, $1/(4r^2)$. This term can be interpreted a potential, that diverges quadratically at the origin, and is very hard to resolve in the position basis. The sum of the potential contributions, $V_\mathrm{total}=1/2x^2+1/(4x^2)$, is plotted in black. Both of these features result in an unstable integrator.

\subsection{Dimensional reduction B: Hankel transform--Implementation}
\label{sec:dimensional_reduction_b}
How to use the Hankel transform to solve for the radial part of an axially symmetric Laplacian was explained in Sec.~\ref{subsec:FHT}. Here, we will give some details on the implementation, show realistic results of the matter-wave lensing and compare to the isotropic case.

Unless one deals with the Gibbs phenomenon, which is a problem that arises when reconstructing a discontinuous function from its expansion coefficients (\cite{Gottlieb_1997}), \eqref{eq:hankel_trafo} requires a periodic input function. We approximate this condition by rescaling the wave function with the radial coordinate, $f(r) = \sqrt{2\pi}\,r\,\psi(r)$ (the prefactor $\sqrt{2\pi}$ comes from the normalization $||\psi||=1$). In logarithmic coordinates, $\psi$ is approximately constant close to the origin, $f$ therefore linear and approximately zero below $r\approx 10^{14}$ (the exact number depends on the peak of the wave function).  Since $f$ goes to zero at both boundaries, $r\xrightarrow[]{}0$ and $r\xrightarrow[]{}\infty$, it will be limited by the numerical precision and so, it is continuous and periodic in the numerical sense.

The full Laplacian is computed in the Fourier-Hankel basis including both transformations (\eqref{eq:fourier_transform} and \eqref{eq:hankel_transform})
\begin{equation}
    \Delta f_\Lambda(\zeta_r, \zeta_z) = \mathcal{H}^{-1}_r \mathcal{F}^{-1}_z (\kappa_z^2 + \kappa_r^2) \mathcal{F}_z \mathcal{H}_r f_\Lambda(\zeta_r, \zeta_z),
\end{equation}
where the ordering of $\mathcal{H}_z$ and $\mathcal{F}_r$ is irrelevant, because they are linear operators, that commute.

In cylinder coordinates, the GPE for the periodic wave function $f_\Lambda$ reads
\begin{eqnarray}
    i \partial_t f_\Lambda =&& \left\{
    \frac{1}{\lambda_r^2} \left[ -\frac{1}{2} \partial_{\zeta_r}^2 \right]
    + 
    \frac{1}{\lambda_z^2} \left[ -\frac{1}{2} \partial_{\zeta_z}^2 \right]
    \right.
    \nonumber \\ &&
    \left. + \frac{1}{\lambda_r^2 \lambda_z} 
    \left[ \frac{1}{2 \bar{\omega}^2}
    \left( \omega_r^2(t_0) \zeta_r^2 + \omega_z^2(t_0) \zeta_z^2 \right) 
    \right. \right.
    \nonumber \\ &&
    \left. \left.+ gN\left|\frac{f_\Lambda}{\sqrt{2\pi}\zeta_r}\right|^2 - \mu \right]
    \right\} f_\Lambda.
    \label{eq:gpe_axial}
\end{eqnarray}
It is to be solved in the logarithmic grid defined by
\begin{align}
    \rho_N &= \log_{10}{(L/2)}, \quad\\
    \Delta\rho &= \frac{\rho_N - \rho_1}{(N-1)}\\
    \rho &= \left[\rho_1, \rho_1 + \Delta\rho, ..., \rho_N - \Delta\rho, \rho_N \right], \\
    r_i &= 10^{\rho_i}\\ 
    k_i &= \frac{\mathrm{offset}}{r_{(N+1)-i}},
\end{align}
where we choose base 10 instead of base $e$ for simplicity. In position space, the wave function $f$ is centered with a judicious choice of $r_1$ and $r_N$. In Hankel space, $\tilde{f}$ is centered by means of the offset parameter, which is the only free parameter. 

Up to this point, the method has been used by Hamilton \cite{Hamilton_2000} in the astronomy context for the computation of power spectra of galaxies. He also provides a detailed description of aliasing and ringing effects. It has been applied in the optics context \cite{Yu_1998} \cite{Ruelas_2016}, where Gaussian beams are simulated using the paraxial approximation, which has the same form as the Schrödinger equation. Hansen \cite{Hansen_1985} gives an overview of other fields where this method is of interest. The most closely related research, however, has been carried out by Bisseling \cite{Bisseling_1985}: He solves for the first few excited states of the Schrödinger equation in a non-isotropic harmonic trap--with the caveat that the Schrödinger equation is linear and the rescaling $\psi \xrightarrow[]{} f$ needs to be done only twice, before and after propagation of the beam (the change of basis is still performed each time step as expected from the split-operator method).

In contrast, the GPE is nonlinear and the original wave function $\psi$ enters the Hamiltonian, which necessitates the rescaling every time step. During the inverse rescaling, $\psi=f/\sqrt{2\pi}r$, the noise floor of $\psi$ at small radii is amplified, violating the conservation of particle number. The integrator becomes unstable--even in the imaginary time evolution.

Expecting $\psi(r)$ to be regular at $r=0$, and $\lim_{\rho \xrightarrow[]{} -\infty} \psi(\rho)=\mathrm{const.}$, we introduce a smoothing of the wave function after each rescaling. We replace the wave function below a certain radius, $r=a$, with the mean of the wave function between $r=a$ and $r=b$:
\begin{align}
    \psi(\rho) &= 
    \begin{cases}
    \frac{1}{b-a} \int_a^b \mathrm{d}r \, \psi(r) & \mathrm{if} \, r<a\\
    \psi(r) & \mathrm{if} \, r\geq a.
    \end{cases}
\end{align}

\begin{figure}
  \includegraphics[width=1\linewidth, left]{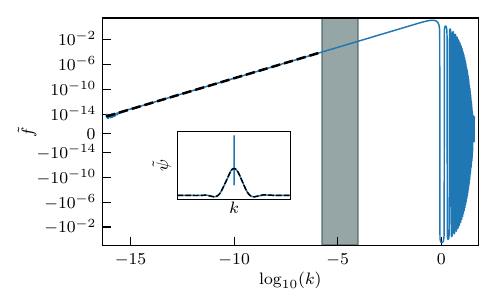}
\caption{Radial cut of the wave function in momentum space with the periodic rescaling in the logarithmic grid ($\tilde{f}$) and the physical wave function ($\tilde{\psi}$, inset). The smoothing indicated by the black dashed line removes the peak in $\tilde{\psi}$.} 
\label{fig:psi_log}
\end{figure}

To get a feeling for how it should look like, we can make a very rough estimate: In position space the wave function is close to the compact Thomas-Fermi profile, which has a sharp cutoff at the Thomas-Fermi radius. If we ignore the inside inverted parabola structure, it is similar to a box. But for a box, we know the Fourier transform. It is a $\mathrm{sinc}$ function--a linearly supressed $\sin$ function. Its features include a central peak (Fig.~\ref{fig:psi_log} inset) and tails oscillating around zero (see $\tilde{f}(k)$ at $\log_{10}(k)>0$). 

The dynamical range of 64 bit float numbers of around $10^{16}$ is used--$10^{-14} \lesssim \tilde{f} \lesssim 10^2$. At small $k$ (and also at small $r$) the noise floor starts to show in $\tilde{f}(k)$, which through the rescaling causes the peak in $\tilde{\psi}(k)$ at the center (see inset). The smoothing takes the average of $\tilde{\psi}$ inside the grey shaded area, effectively replacing the blue with the black dashed line and overwriting the noise floor.

To the best of our knowledge, the axially symmetric split-step integrator using Hankel functions in the radial direction has not been applied to solving the GPE. It is a very useful tool when the wave function develops a lot of features and resolution would become an issue in 3D (anharmonic lens), when many wave functions need to be propagated (thermal cloud), or when computational performance is limited (local computation, without HPC), see App.~\ref{sec:benchmark}.


\section{Finite-size effects}
\label{sec:finite_size_effects}

As a validation to our hypothesis that the time evolution is dominated by finite-size effects (Fig.~\ref{fig:diffraction_axi-symm}), we construct a reduced Hamiltonian, which after the lens discards all terms except the one we suspect to be the main driver, namely $H_K(\zeta_r)$: 
\begin{equation}
    H_\mathrm{red.}= 
    \begin{cases}
        H\qquad \quad t<t_\mathrm{lens}\\
        H_K(\zeta_r) \, t\geq t_\mathrm{lens}.
    \end{cases}
    \label{eq:reduced_hamiltonian}
\end{equation}

\begin{figure}
\includegraphics[width=1\linewidth, left]{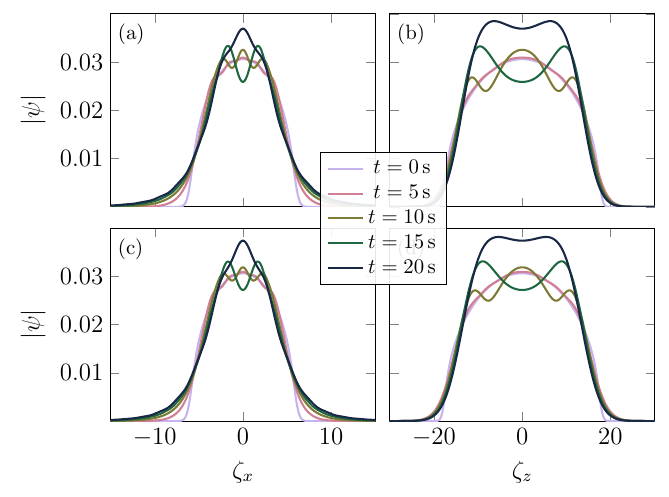}
\caption{The time evolution of the wave function of a large BEC ($10^6$ atoms) under the full Hamiltonian (a and b) and the reduced Hamiltonian (c and d) in \eqref{eq:reduced_hamiltonian}, using the late lensing pulse.}
\label{fig:compare_reduced_hamiltonian}
\end{figure}

There are hardly any differences in the time evolution of a wave function evolving unter the full (a and b) and the reduced Hamiltonian (c and d) in Fig.~\ref{fig:compare_reduced_hamiltonian} indicating that our hypothesis was correct and that most of the time evolution is sourced by $H_K(\zeta_r)$. 

To further rule out the influence of finite-size effects from the orthogonal $\zeta_z$-direction sourced by $H_K(\zeta_z)$, we conducted a similar procedure. This time, the reduced Hamiltonian discards all terms besides $H_K(\zeta_z)$ after the lens. For the BEC with $10^6$ atoms there was virtually no evolution in the wave function, which indicates that this term is irrelevant. With a smaller BEC ($10^4$ atoms) the situation is more delicate, as the mean-field potential is weak to begin with. Indeed, we observe that the finite-size effects in the $z$-direction are not negligible and deformed the wave function slightly.

In the context of the reduced Hamiltonian, which is independent of $z$, it is interesting to understand how the features observed in the wave function propagate in the $z$-direction. Consider slices of $\psi(r,z,t)$ for fixed $z$. In general, the time evolution of the wave function, $i\partial_t\psi=H_k(r)\psi$, will depend on $z$, because each slice has a different shape. That is how distortions in the wave function can also travel along $z$. 


\section{Asymptotic kinetic energies}
\label{sec:asymptotic_energies}
We get to \eqref{eq:asymptotic_energy} by taking the following steps:
\begin{enumerate}[topsep=5pt,itemsep=1ex,partopsep=2ex,parsep=0ex, label=(\arabic*)]
    \item Start from the $\langle p^2/(2m) \rangle$ integral,
    \item Integrate by parts to get to a form familiar from second quantization, $\langle E_\mathrm{kin} \rangle = \int_{-\infty}^\infty \mathrm{d}^3x \nabla \psi^* \frac{\hbar^2}{2m} \nabla \psi$. The boundary term is neglected, since the wave function decays quickly.
    \item Use the dimensionless variables, i.e. \eqref{eq:dimensionless_variables},
    \item Follow the expansion of the BEC with the scaling approach, by employing \eqref{eq:psi_rescaled}
    \item Neglect terms $\propto \partial_\mu \psi_\Lambda$ in this Thomas-Fermi approximation 
    \item Insert the Thomas-Fermi state, $\psi_\mathrm{TF} = \frac{\bar{\mu}}{\bar{g}N} \left( 1 - \frac{\bar{\zeta}_i^2}{\bar{\zeta}_{r,TF}^2} \right)_+$
    \item Go to ellipsoidal coordinates $\bar{\zeta}_i' = \omega_i / \omega_m \bar{\zeta}_i$ to make the three integrands identical. One can equate one integrand to one third of the integral over the corresponding spherical coordinates.
    \item Finally, inserting the normalization condition $\langle \bar{\psi}'_\Lambda | \bar{\psi}'_\Lambda \rangle = 1$ and $\bar{\mu} = 1/2 (\bar{\zeta}'_{r,\mathrm{TF}})^2$ results in the given expression.
\end{enumerate}
It states the asymptotic kinetic energy of the BEC in the three directions expanding freely from a harmonic trap with the angular frequencies $\omega_i$. Limitations to this expression come with small BECs (low atom numbers) and beyond free expansion lensing schemes, particularly the ones outlined in this work, where $\partial_\mu \psi$ can no longer be neglected and diffraction effects due to the finite size of the BEC appear.


\section{Benchmark}
\label{sec:benchmark}
It is an unsurprising fact that a more complex simulation needing more memory also needs more computational time to evolve. Therefore, it is natural to think of the \textit{computational time} as a function of the \textit{memory size}, which in turn depends on the complexity of the system to simulate. Additionaly, there is a link between the two through the \textit{memory bandwidth}. It is the limiting factor in the presented split-operator method, because of the simple point-wise multiplications and FFTs. They do not require many operations on each data point and need little computational power compared to a matrix-vector multiplication with full matrices for example.

\subsection{Computational time}
\label{subsec:compute_time}
\begin{figure}
    \includegraphics[width=1\linewidth, left]{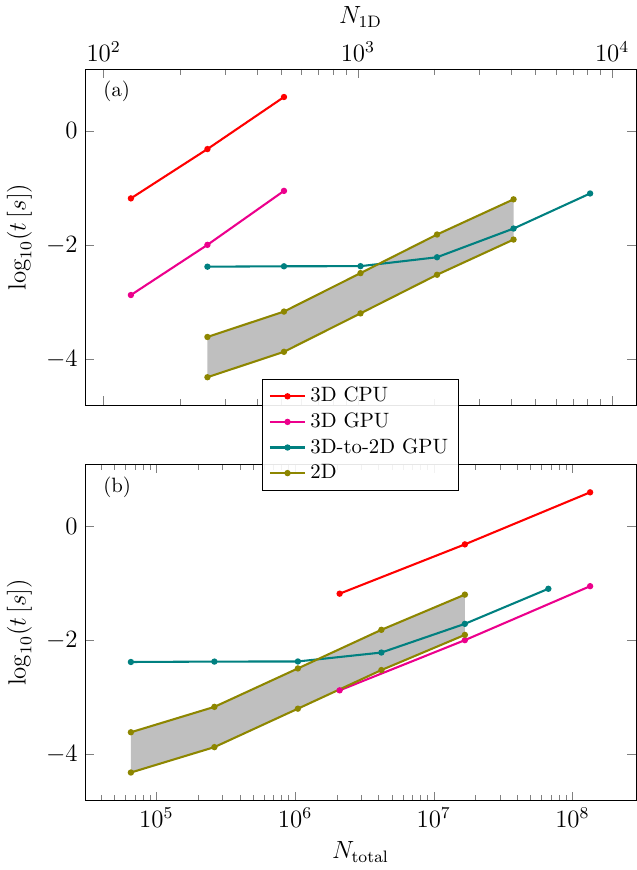}
    \caption{Computational time per iteration step of the split-opterator method as a function of the number of grid points along one direction (a), and as a function of the total number of grid points (b)}
    \label{fig:performance}
\end{figure}

Fig.~\ref{fig:performance} illustrates the computational time for propagating the wave function one time step. The same data is plotted as a function of the number of grid points along one dimension, $N_{1D}$, (a) and the total number of grid points, $N_\mathrm{total}$, (b). If the time step is constant over the integration, the total compute time is related to the time for one integration step and the physical evolution time by $T_\mathrm{comp.} = \Delta t N_\mathrm{step} = \Delta t \omega_m T_\mathrm{evol.}$, where $N_\mathrm{step}$ is the number of time steps, $T_\mathrm{evol.}$ is the physical evolution time in seconds and $\omega_m$ translates between dimensionfull and dimensionless time (\eqref{eq:dimensionless_variables}).
. 

GPUs with their many cores, but mainly with their high-bandwith memory (vram) are well suited for the multiplications and FFTs and can be almost two orders of magnitude faster than the same code run on a CPU and system memory (ram). These 3D codes scale poorly with respect to the basis size, $T \propto N_\mathrm{1D}^3$. Compare that to the code with the dimensional reduction to effectively 2D, $T \propto N_\mathrm{1D}^2$, which alleviates possible memory issues by saving one spatial dimension. It can be used with more complex scenarios like anharmonic lenses, or just speed up the computation. 

One has to keep in mind that the dimensional reduction has an overhead, which diminishes its advantages with small grids, especially at $N_\mathrm{total}\lesssim 10^6$ (b). Reasons (not in order) include the additional operation of rescaling the wave function each time step, interpreting this additional code in the case of a python implementation--a precompiled C++ implementation can be faster. Further reasons are additional CPU-GPU communication and lastly the GPU architecture: A GPU with more cores is only faster if all of them are busy, which is not necessarily the case at smaller grids.

Accounting for differences in GPU performance based on computational or bandwidth limitations (grey shaded area), we arrive at a performance comparable to Fioroni et al. (\cite{Fioroni_2024}). Besides other applications, they also investigate the dynamics of a BEC strongly confined in one (or two) direction(s), where the dynamics of the system is effectively (one) two-dimensional like in lattices. The mean-field interaction was renormalized to account for the orthogonal dimension(s) (see also \cite{Salasnich_2002}). This consitutes an approximate, but analytical approach do the dimensional reduction. In contrast, the Hankel-based method exacly models an axially symmetric, but three-dimensional BEC by merging the $x$- and $y$-directions into a radial direction.

\subsection{Memory requirements}
\label{subsec:memory_requirements}
We estimate the memory requirements from the size of the Fourier basis for any given ground state. For simplicity, we choose an isotropic BEC and track where the wave function is below the noise floor of the double precision floating point numbers. This results in two numbers, $x_\mathrm{max}$ and $k_\mathrm{max}$, representing the box size in position- and momentum-space, respectively. The Nyqist theorem then relates the product of the two to the total number of grid points, $n$:
\begin{equation}
n = \frac{L}{\Delta x} + 1 = \frac{2x_\mathrm{max}}{2\pi/k_\mathrm{max}} + 1 = \frac{x_\mathrm{max}k_\mathrm{max}}{\pi} + 1.
\label{eq:Nyquist}
\end{equation}
Since the non-linear self-interaction has an effect on the density profile, so we choose Rubidium as the atomic species and sweep the number of atoms, $N$, in the BEC. 

\begin{figure}
\includegraphics[width=1\linewidth, left]{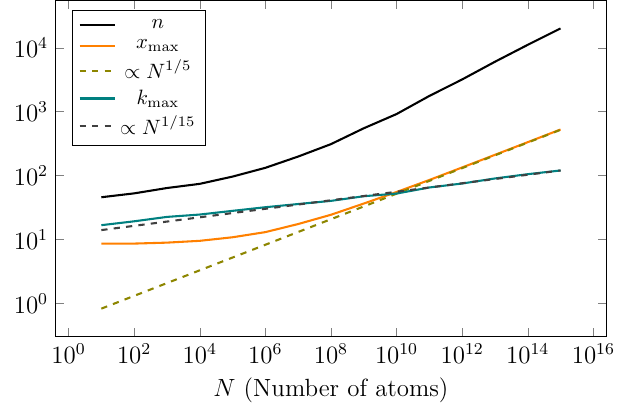}
\caption{Minimal box size in momentum- and position-space to resolve the wave function of the ground state of an isotropic Rubidium BEC with $10<N<10^{14}$ atoms to numerical precision. The number of grid points for each direction, $n$, follows from \eqref{eq:Nyquist}. All quantities are dimensionless (see \eqref{eq:dimensionless_variables}) and plotted on the same axis.}
\label{fig:resolution_requirements}
\end{figure}

From Fig.~\ref{fig:resolution_requirements} we conclude: In $x$-space the BEC progresses from a Gaussian to the Thomas-Fermi state with increasing atom number. Once the Thomas-Fermi state is a good approximation, the required box size scales with the Thomas-Fermi radius $x_\mathrm{max} \propto N^{1/5}$. A similar power-law scaling is found in $k$-space: $k_\mathrm{max} \propto N^{1/15}$. 
BECs in anisotropic traps have in principle three pairs of $x_\mathrm{max}$ and $k_\mathrm{max}$ and the transition from a Gaussian shape to the inverted parabola will occur at a different atom number compared to the isotropic case. Additionally, the isotropic BEC can be represented in a one-dimensional box, whereas the anisotropic necessarily requires a two- or three-dimensional box, elevating the number of grid points to $n^2$ or $n^3$.

\section{Operators in the expanding coordinate frame}
\label{sec:operators}
Under a change of coordinates $y^\mu=(t, y^i) \xrightarrow[]{} x^\mu=(t'=t, x^i)$ from the scaling approach, the corresponding partial derivatives changes as
\begin{equation}
    \frac{\partial \psi}{\partial y^\nu} = \left( \frac{\partial x^\mu}{\partial y^\nu}\right) \left(\frac{\partial \psi}{\partial x^\mu}\right).
\end{equation}
This means in particular that the operators in \eqref{eq:gpe} can be substituted according to
\begin{align}
    \left. \frac{\partial \psi}{\partial y^0} \right|_{y^i=\mathrm{const.}}
    &= \frac{\partial \psi}{\partial t} \nonumber \\
    &= \left( \frac{\partial x^\mu}{\partial t}\right) \left(\frac{\partial \psi}{\partial x^\mu}\right) \nonumber \\
    &= \underbracket{\left( \frac{\partial t'}{\partial t}\right)}_{=1} \left(\frac{\partial \psi}{\partial t'}\right) 
    + \left( \frac{\partial x^i}{\partial t}\right) \left(\frac{\partial \psi}{\partial x^i}\right) \nonumber \\
    &= \frac{\partial \psi}{\partial t'} + \partial_{t} \left[\left(\Lambda^{-1}\right)_{ji} x^i\right] \left(\frac{\partial \psi}{\partial x^i}\right),
    \label{eq:operators_scaling1}
\end{align}
\begin{align}
    \left. \frac{\partial \psi}{\partial y^i} \right|_{y^0=\mathrm{const.}}
    &= \left( \frac{\partial x^\mu}{\partial y^i}\right) \left(\frac{\partial \psi}{\partial x^\mu}\right) \nonumber \\
    &= \underbracket{\left( \frac{\partial t'}{\partial y^i}\right)}_{=0} \left(\frac{\partial \psi}{\partial t'}\right) 
    + \left( \frac{\partial x^i}{\partial y^i}\right) \left(\frac{\partial \psi}{\partial x^i}\right) \nonumber \\
    &= \left(\Lambda^{-1}\right)_{ji} \left(\frac{\partial \psi}{\partial x^i}\right).
    \label{eq:operators_scaling2}
\end{align}


\section{Direct comparison of the integrators}
\begin{figure}
    \includegraphics[width=1\linewidth, left]{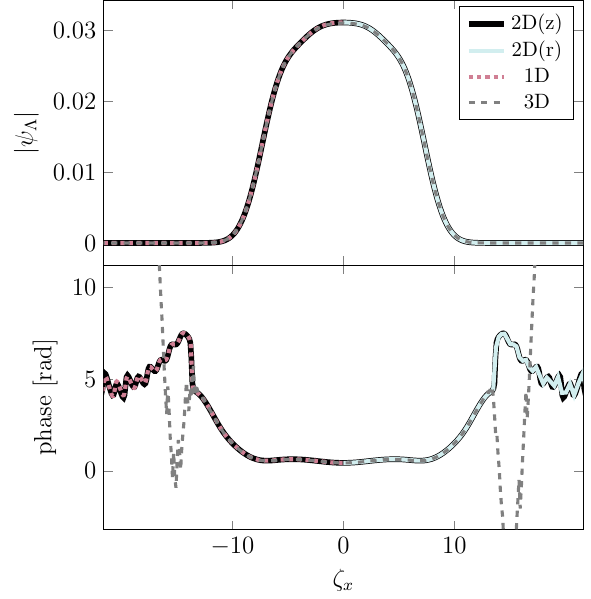}
    \caption{Comparison of three integrators propagating the wave function of an isotropic BEC for $\SI{20}{\second}$ using the scaling approach and a collimating matter-wave lens at $t_L=\SI{30}{\milli\second}$}
    \label{fig:comparison_iso}
\end{figure}

To check the consistency of our code, we compare the output of the three-dimensional, the effectively two-dimensional Hankel-Fourier-based and the discrete sine transform integrator directly:

Fig.~\ref{fig:comparison_iso} shows the density and phase of an isotropic BEC. The wave function is propagated for $\SI{20}{\second}$ and the lensing scheme contains the early lens, which collimates the expansion at $t_L=\SI{30}{\milli\second}$. The three propagators give BEC densities, which are indistinguishable by eye (a). In the central region, where the density is much larger than zero, even the phase is virtually identical. However, differences in the three integrators appear in the tails of the wave function at $x\approx15$ (b). These tails require a high spatial resolution, which is costly and sometimes not feasible especially with the 3D integrator.

\begin{figure}
    \includegraphics[width=1\linewidth, left]{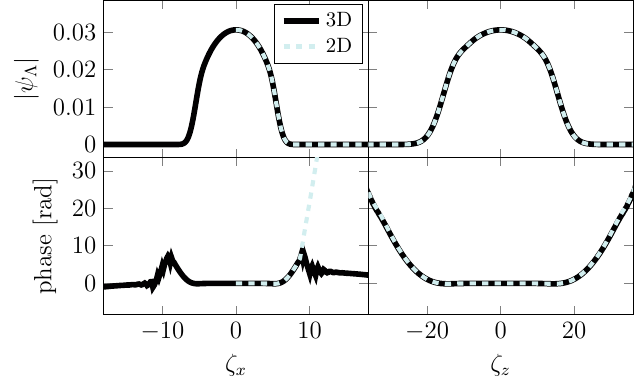}
    \caption{Anisotropic BEC at $t=\SI{1}{\second}$ from the 2D and 3D integrator inlcuding the late lens; good agreement in the relevant region}
    \label{fig:comparison_aniso}
\end{figure}

Going beyond the simplest, spherically symmetric case, we compare the 2D and 3D integrators for the anisotropic BEC including the late lens at $t_\mathrm{L}=\SI{100}{\milli\second}$. Fig.~\ref{fig:comparison_aniso} shows the densitiy and phase of the BEC along the x- (a and c) and z-axis (b and d) at $t=\SI{1}{\second}$. The densities agree well, but differences show in the phase, especially at the tails, where the density is low. 
. 

\vspace{5cm}